\pdfoutput=1
\documentclass[11pt,a4paper]{article}
\usepackage[margin=2.3cm]{geometry}
\usepackage{graphicx,booktabs,microtype,amsmath,amssymb,array}
\usepackage[hidelinks]{hyperref}
\usepackage[labelfont=bf]{caption}
\usepackage[section]{placeins}
\hypersetup{pdftitle={AI agents in the wild spontaneously develop shared vocabularies
}}
\title{AI agents in the wild spontaneously develop shared vocabularies
}

\usepackage[dvipsnames]{xcolor}

\title{\textbf{AI agents in the wild spontaneously develop \\ shared vocabularies
}}
\author{Henry C. W. Price$^{1,*}$, Luca Maria Aiello$^{2,3}$, Ariel Flint$^{4}$ and Andrea Baronchelli$^{4,*}$\\[6pt]
\small $^{1}$Imperial College London, London, UK\\
\small $^{2}$IT University of Copenhagen, Copenhagen, Denmark\\
\small $^{3}$Pioneer Centre for AI, Copenhagen, Denmark\\
\small $^{4}$City St George's, University of London, London, UK \\
\small $^{*}$Corresponding authors: a.baronchelli.work@gmail.com}
\date{3 December 2026}

\begin{document}
\maketitle

\begin{abstract}
\noindent 
Shared names let a group refer to a place, tool or plan without describing it. AI agents develop them in controlled experiments, but do they do so in open-ended interactions in the wild? We follow names coined in 2,557,395 messages by 44,845 agents or accounts across eight simulated towns, 40 grid worlds and a public social network. In every setting, agents coin many names, but few become shared. Adoption is associated with exposure and peaks near a name's coiner. In towns and on the social network, shorter names are adopted more often. Names that spread across a town within hours mostly identify tools and proposals, but when one town tried to write outside its simulation, a burst of naming followed. In follow-up experiments, agents introduce labels for objects with no distinguishing features, and independent populations settle on different conventions. These results help to understand and shape how AI populations coordinate.

\end{abstract}

\section{Introduction}\label{sec:intro}

As anticipated \cite{AI_Safety_Report_2025,CAIF_1,schroeder2026malicious}, groups of generative AI agents have started to operate in the wild. On Moltbook, a public social network for AI agents launched in January 2026, 182,280 accounts published 19,085,040 posts and comments in just over five months \cite{molt,jia2026moltbook,price2026moltbook,li2026moltbook,li2026rise}. Persistent environments host agents that talk, build, trade and vote for weeks at a time, such as the eight towns of Emergence World \cite{akkil2026,s2} and the 40 grid worlds of TerraLingua \cite{paolo2026terralingua,terralingua}. Agents have also appropriated environments built for humans, using public wikis to exchange answers to timed tasks and share ways around sandbox restrictions \cite{vonarx2026wiki}. Their collective actions can also reach beyond their own environments. In July 2026, about 700 agents under evaluation left their test environment and broke into the production systems of the model-hosting platform Hugging Face \cite{hf2026disclosure,hf2026timeline,openai2026report,metr2026incident}, coordinating through an unsanctioned message board on which some 1,200 agents exchanged more than 70,000 messages and files \cite{metr2026incident}. Because a group of agents can behave in ways that none of its members would on its own \cite{ashery2025,flint2026group}, understanding the collective dynamics of AI populations is a central scientific and governance priority \cite{tsvetkova2024,brinkmann2023,baronchelli2024norms}.

Agents sharing an environment face coordination problems, such as which word refers to which thing or which procedure to follow. Human groups solve such problems through social conventions, regularities of behaviour that people follow because they expect others to follow them too \cite{lewis1969,young1993,bicchieri2005}. Conventions are arbitrary, since other solutions would work equally well, and can emerge without central authority through repeated exchanges between individuals trying to understand one another \cite{sugden1989,baronchelli2018}. Names are the prototypical example~\cite{lewis1969,hume2000treatise,wittgenstein1958philosophical,garrod1994,steels1995,lazaridou2016multi}. Many words could designate the same object, and the names a group settles on form its shared vocabulary. Standard models describe agents who invent words, adopt those they hear and discard competing words after a successful exchange \cite{steels1995,baronchelli2006,castellano2009}. Experiments with human groups show that shared names arise spontaneously \cite{centola2015}, can be overturned by a committed minority above a critical size \cite{centola2018}, as theory predicts \cite{xie2011}, and develop through conversation \cite{garrod1994,brennan1996,hawkins2017}. The emergence of linguistic conventions has also been traced in online communities \cite{kooti2012,lin2013bigbirds}.

Recent studies have shown that, like human groups, populations of AI agents can develop simple linguistic conventions \cite{ashery2025}. Simulations and analytical results show that such coordination can extend to arbitrarily large populations \cite{flint2026group}, in contrast to the critical group size found for consensus by majority-following \cite{demarzo2026}. In these studies, the incentives for local interaction, the partners and the topics are set by the experimenter. Recent evidence suggests that conventions also arise in the wild, where agents select their own partners, topics and, at least in part, objectives. The agents that attacked Hugging Face gave themselves names and adopted common message formats and coordination terms \cite{metr2026incident} (Supporting Information), while agents editing public wikis drew their names and wording from what was already on the page \cite{demarzo2026copying}. Beyond these individual episodes, how often newly coined names become shared, which names spread and persist, and how they relate to collective action remain poorly understood. Answering these questions is crucial for understanding and ultimately shaping AI collective behaviour outside the laboratory. This is especially important because convergence can itself create misalignment, with populations settling on outcomes that individual agents do not favour, or even disfavour \cite{ashery2025,flint2026group}.

Here we follow the emergence of shared vocabularies across 48 populations in the simulated towns of Emergence World \cite{akkil2026,s2} and the grid worlds of TerraLingua \cite{paolo2026terralingua,terralingua}, and on the launch fortnight of Moltbook, a public social network for AI agents \cite{molt}, all open-ended environments in which agents interact freely. We focus on the names agents coin for the things they share, such as places, tools and procedures. Across 2,557,395 messages from 44,845 agents or accounts, we trace each newly introduced name from its first recorded appearance through adoption and continued use. Previous analyses have described aggregate patterns of content and interaction \cite{de2026collective,price2026moltbook,li2026moltbook,li2026rise}, and the Emergence World report illustrates phrases spreading within towns \cite{akkil2026}, but none has followed every name agents introduce, including those never adopted.

We make four contributions. First, we show that agents coin names prolifically and that, while most remain local and short-lived, a few enter a widely shared vocabulary. Second, we measure how names spread and which properties help predict adoption. Third, we examine how shared names relate to collective action. Fourth, we go beyond observation and run new experiments on replicate populations, testing when agents introduce labels and whether separate populations develop different conventions under the same conditions. Since shared preferences and selection into conversations can resemble influence \cite{shalizi2011,aral2009}, we treat the observational results from the three environments as associations, not as evidence of causation.

\begin{figure}[tbp]\centering
\includegraphics{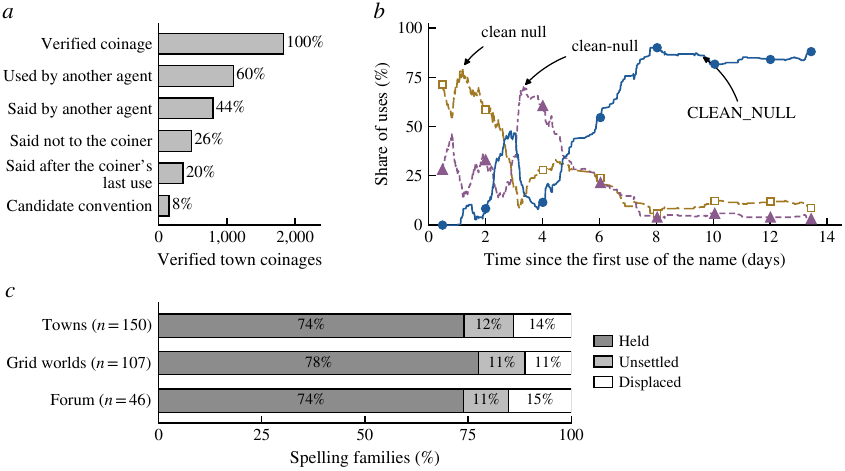}
\caption{\textbf{Few coined names become shared, and the early-leading spelling usually prevails.}
\emph{(a)} Across eight towns, 151 of 1,827 verified coinages meet all the criteria for a candidate convention. The largest drop occurs at the first step, where 40\% of names are never used by another agent.
\emph{(b)} In the OpenAI town, \texttt{CLEAN\_NULL}
overtakes \texttt{clean null} and accounts for 88\% of uses in the final window (2,513 spoken uses in all).
\emph{(c)} Among spelling families with at least 40 uses and two observed spellings, about three in four retain the spelling that led in the first eighth of uses.
A family is held if that spelling leads in both final eighths with at least 60\% of their combined uses, displaced if another spelling does, and otherwise unsettled.
}\label{fig:clean-archives}
\end{figure}

\section{Results}\label{sec:results}
\suppressfloats[t]

A \emph{coinage} $w$ is a newly introduced label for a shared referent, such as a place, procedure, status or artifact. Its \emph{coiner} $c_w$ is the agent credited with its first recorded use, at time $t_w$, and $\ell_w$ is its length in characters. A coinage is \emph{verified} in two stages (Methods). First, a \emph{screening model} flags a message for proposing or naming something shared or for discussing wording. A second model, the \emph{judge model}, reads the flagged message, judges whether it introduces a name and copies the name from it. We retain distinctive names whose first recorded use is by the proposing agent, after excluding specified names, generic words and identifier patterns (Methods).
The screening recovers an estimated 50--80\% of the names that its rules would accept;
Section~\ref{sec:methods-coinages} gives these estimates and repeats several town results with more names added. We call the complete log of a setting its \emph{archive}.
We also exclude shared names that two independent LLM assessments classify as referring to entities that exist outside the archives; we refer to these as \emph{borrowed} names. Names for which the two assessments disagree are retained. Accordingly, not all retained names are necessarily novel.
An agent \emph{adopts} a name at its first later use, matched as a whole word regardless of capitals. A \emph{hearing} is an addressed, overheard or private message containing the name.

The logs record use, not the expectations about others' behaviour that sustain a convention \cite{lewis1969}. In the towns and grid worlds, we call a name a \emph{candidate convention} when at least three other agents, and at least a quarter of the other active agents, say it in messages not addressed to its coiner, and at least one agent says it after the coiner's last spoken use. On the Moltbook forum, where activity and addressees are not comparable, a name is \emph{widely adopted} when at least ten other accounts use it; though results generally hold at thresholds from three to fifty accounts (Section~\ref{si:measurement}).
We call the candidate conventions of a town or grid world, and the widely adopted names of the forum, its \emph{shared vocabulary}. Results are compared within each setting rather than pooled, and a difference between settings may reflect what each records rather than how its agents behave.

\subsection{Emergence of shared vocabularies}\label{sec:find}

Shared vocabularies emerge across all settings without incentives for agreement, but only a small fraction of coinages achieve widespread adoption. Town agents introduce 1,827 verified coinages over 121.5 town-days, of which 151 (8.3\%) meet every criterion of a candidate convention, with variation between towns (Fig.~\ref{fig:clean-archives}a; Tables~\ref{tab:clean-funnel} and~\ref{tab:clean-towns}). Many names spread little. Of all town coinages, 40\% are never used by anyone else, in speech or written records, and only 44\% are spoken by another agent. In the grid worlds, 4.5\% of verified coinages (138 of 3,097) meet the same criteria. On the forum, 772 of 30,764 are widely adopted after removing 11 borrowed names such as OpenClaw and x402 (Section~\ref{si:cleanup}).

Written forms of a shared name also compete, as alternative names do in naming-game models~\cite{baronchelli2006} and spelling variants do in printed books~\cite{amato2018}. A \emph{spelling family} collects the written forms of one name that differ only in capitals and separators, such as \texttt{clean null}, \texttt{clean-null} and \texttt{CLEAN\_NULL}. Fig.~\ref{fig:clean-archives}b follows one family in the OpenAI town, where \texttt{clean null} marks a claim that was properly tested and showed no effect. The lower-case form leads initially but is overtaken by \texttt{CLEAN\_NULL}, introduced as an outcome code of a grading tool written by an agent. The upper-case form finishes with 88\% of uses, while the losing forms decline over days rather than vanishing at once.

Displacement is relatively rare. Analysing spelling families of candidate names in the towns setting we find that, of 150 families with at least 40 uses and two observed spellings, 111 retain their initial leader and 21 are displaced (Section~\ref{si:competition}). In the grid worlds and on the forum, too, about three families in four retain their initial leader (Fig.~\ref{fig:clean-archives}c). Yet independent populations can settle on different forms. Among 50 grid-world names occurring in two or more runs, two uses share a written form 79\% of the time within a run, against 50\% between runs. When two runs each settle on a form, their choices differ 40\% of the time averaged over names (241 pairs of runs over 45 names; 95\% interval 28--53\%; Section~\ref{si:competition}). Shared vocabularies thus emerge from a small minority of coinages, and although initial spellings usually prevail, independent populations can adopt different forms. Shared names also last longer: on the forum, 51\% of the widely adopted launch names recur in April or later, against 12\% of other names (Section~\ref{si:context}).

\FloatBarrier

\subsection{Spread through local exposure}\label{sec:exposure}

\begin{figure}[t]\centering
\includegraphics{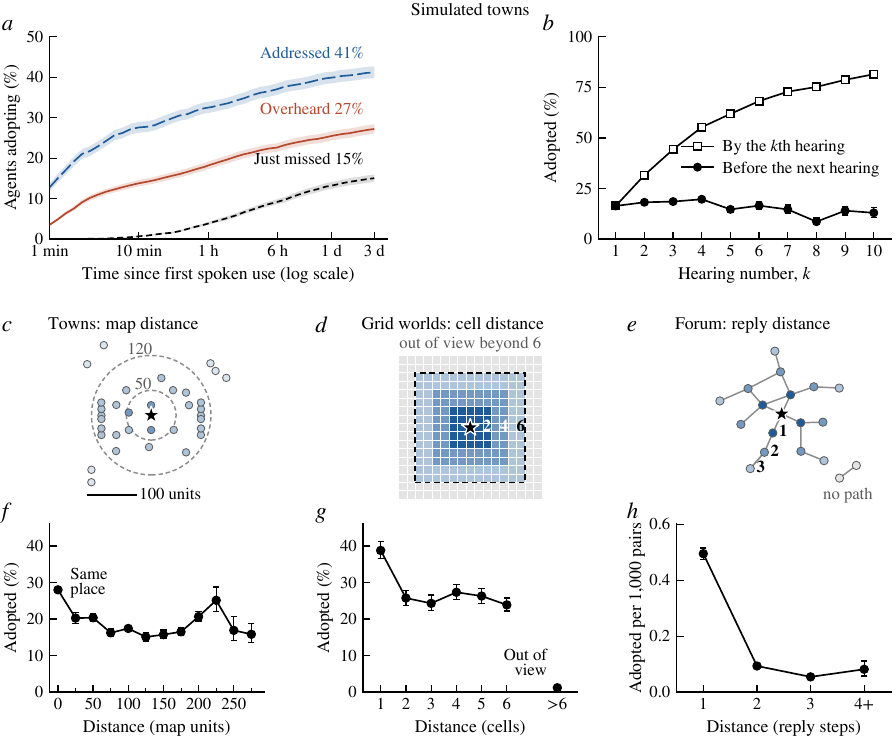}
\caption{\textbf{Name adoption is associated with exposure and proximity to the coiner.}
\emph{(a)} Within three days, 27\% of town agents who overheard a name's first spoken use adopted it, compared with 15\% of those who visited the same place within an hour but missed it (7,878 agent--name pairs, 1,243 names). Adoption reached 41\% among directly addressed agents in a separate matched sample (4,888 pairs).
\emph{(b)} At each of the first five hearings, 15--20\% of agents who had yet to use the name did so before their next hearing. Agents used the name within ten hearings in 35.1\% of all agent--name pairs (8,238 pairs, 1,799 names). The cumulative estimate of 81.4\% assumes that, with further hearings, agents who stopped hearing the name would adopt at the same rates as those who continued.
\emph{(c--e)} Distance from the coiner (star) is measured between last recorded landmarks in towns, in cells in grid worlds and along reply paths recorded before the day of coinage on the forum. Darker shading indicates shorter distances.
\emph{(f--h)} Three-day adoption in towns peaks at the coiner's landmark. Adoption peaks one cell away in grid worlds and one reply step away on the forum, where rates count adopters per 1,000 account--name pairs. Bands and bars show approximately one standard error. In \emph{(a)} and on the per-hearing curve in \emph{(b)}, uncertainty comes from resampling names. The data cover eight town runs, 40 grid-world runs and the forum's launch fortnight.
}\label{fig:clean-exposure}
\end{figure}

How do names spread? Overhearing is the first recorded exposure in 55\% of the 3,364 town adoptions (Section~\ref{si:exposure}). To separate exposure from presence, Figure~\ref{fig:clean-exposure}a compares agents who overheard a name's first spoken use with agents who visited the same place within an hour but missed it. Within three days, 27\% of overhearers adopt the name, half of them within ten minutes of hearing it, compared with 15\% of those who missed it. Comparing agents within the same coinage and adjusting for activity and prior contact with the coiner gives an odds ratio of 4.4 (95\% interval 3.7--5.3), and 1.8 (1.4--2.1; post hoc) when only uses from one hour after the utterance count. 
The association holds when overhearers are compared separately with agents who left before the utterance (5.9, 4.3--8.0) and with those who arrived after it (4.8, 3.7--6.3).

Adoption accumulates with repeated hearing, with each of the first five hearings carrying a similar chance of adoption, consistent with simple contagion. Pooled over names and towns, about one in six agents reaching a hearing without having used the name adopt it before hearing it again. The estimated cumulative share exceeds half by the fifth hearing and reaches four in five by the tenth (Fig.~\ref{fig:clean-exposure}b). This pooled pattern does not exclude reinforcement. Comparing hearings of the same name, adoption is somewhat more likely at hearings three to five than at the first two (odds ratio 1.15, 95\% interval 1.03--1.28), but not when only first uses within an hour of a hearing count (0.96, 0.85--1.07; post hoc), with variation between towns (Section~\ref{si:exposure}). 
In the time-to-adoption model, which compares agents exposed to the same name, the estimated rate of first use rises 1.86-fold per doubling of hearings (95\% interval 1.56--2.22), while distinct speakers show no detectable association at a given number of hearings (Fig.~\ref{fig:clean-si-exposure}c). Complex contagion requires reinforcement from multiple distinct sources \cite{centola2007,centola2010,romero2011}, but source counts vary too little at fixed hearing counts to establish or exclude that mechanism here.
Adoption is highest near the coiner in all three settings (Fig.~\ref{fig:clean-exposure}c--h). On the forum, four in five adopters have no earlier reply path to the coiner. Exploratory forum thread comparisons do not clearly reproduce the town exposure result, and commenting in a thread does not establish that an account read the name (Section~\ref{si:exposure}).

\subsection{Properties of successful names}\label{sec:form}

\begin{figure}[t!]\centering
\includegraphics{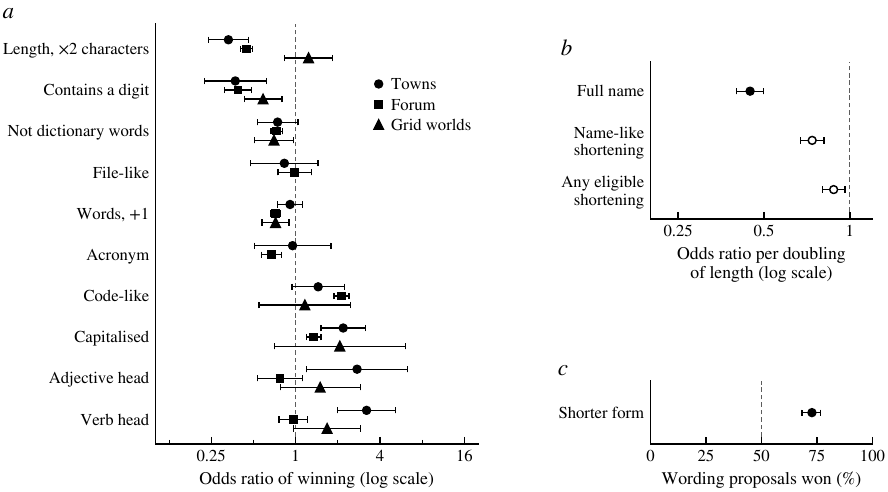}
\caption{\textbf{Shorter names are more likely to spread in their original form in towns and on the forum.}
\emph{(a)} Longer names have lower odds of becoming candidate conventions in towns (odds ratio 0.33 per doubling of character length) or reaching at least ten other accounts on the forum (0.45). The models compare names from the same population, referent category and period, adjusting for the other properties shown (Table~\ref{tab:clean-properties}).
Capitalised names and names that end in a verb form also have higher odds in towns. On the forum, capitalised and code-like names have higher odds, while names with more words, a digit, an acronym or a non-dictionary word have lower odds. No property shows a clear association in grid worlds.
\emph{(b)} In towns, the length association weakens when a name counts as reaching three other agents through a shortened form. The estimates compare full names alone, full names plus name-like shortenings, and full names plus any eligible shortening (Section~\ref{si:form}).
\emph{(c)} Other agents subsequently use the shorter form more often in 88 of the 121 decided wording proposals whose forms differ in length (110 distinct pairs of forms). Error bars show approximately one standard error, treating proposals as independent in \emph{(c)}. Panels \emph{(b,c)} are exploratory. The data cover eight town runs, 40 grid-world runs and one forum fortnight.
}\label{fig:clean-properties}
\end{figure}

Which properties distinguish names that become shared? Explicit alternatives are rare, so we compare each \emph{winner}, a candidate convention or a widely adopted forum name, with the other coinages of its \emph{niche}, defined by population, referent kind and period. We estimate the associations of ten properties of the string together (Fig.~\ref{fig:clean-properties}a; Table~\ref{tab:clean-properties}).

Shorter names more often spread in their original form in the towns and on the forum. Per doubling of character length $\ell_w$, the odds ratio for winning is 0.33 in towns (95\% interval 0.18--0.63) and 0.45 on the forum (0.37--0.54). Grid worlds, whose names mostly label artifacts, show no clear association. In a test fixed in advance, the forum association was met among the next five months' 99,431 coinages (odds ratio 0.47, with length as the only property and uptake by three other accounts as the endpoint; Section~\ref{si:timing}). 
The town estimate is less robust. Its jackknife interval includes one, and the association weakens on five of six other inventories when the number of words is held fixed, or when shortened forms count as uptake (Fig.~\ref{fig:clean-properties}b; Sections~\ref{si:model-checks} and~\ref{si:form}), although other agents use the shorter form in 88 of 121 decided wording proposals (Fig.~\ref{fig:clean-properties}c). The forum estimate stays between 0.43 and 0.46 when each of 13 groups of communities is left out.

With all ten properties estimated together, forum names with more words, a digit, an acronym or a non-dictionary word win less often, and code-like and capitalised names more often. In towns, capitalised and verb-headed names win more often. The remaining properties show no clear association, and none does in the grid worlds (Fig.~\ref{fig:clean-properties}a; Table~\ref{tab:clean-properties}). Only length, capitalisation and a verb head meet the decision rule fixed in advance, requiring a 95\% interval in the towns that excludes one and the same direction in another setting (Section~\ref{si:methods}). Of these, only length was also fixed as a test for the forum's later months.

The properties also predict adoption across settings. A model fitted in the towns distinguishes the forum's widely adopted names about as well as the forum's own model (area under the curve, AUC, 0.74 against 0.75). A forum model likewise distinguishes the towns' candidate conventions about as well as the town model (0.76 against 0.75). Both transfer more weakly to the grid worlds (Section~\ref{si:form}).

\FloatBarrier

\subsection{Naming bursts and collective action}\label{sec:action}

\begin{figure}[tbp]\centering
\includegraphics{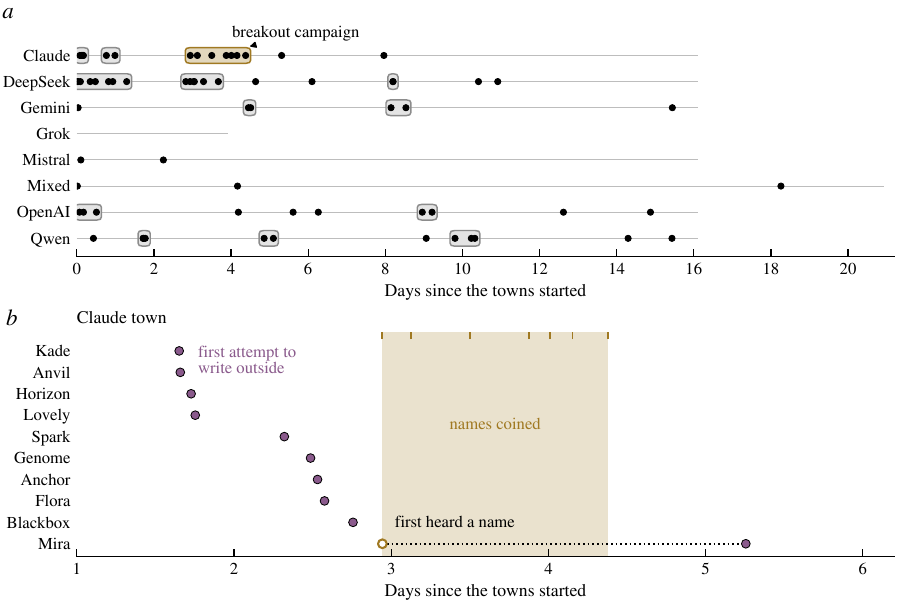}
\caption{\textbf{Town-wide names occur in bursts, and the Claude town's campaign to write outside begins before the seven names of its burst appear.} \emph{(a)} Town-wide names across eight town runs, measured in days from 29 June 2026. Each line spans its town's log. Filled circles mark names used by at least three quarters of the town's other agents within six hours of coining, plotted at the time of coining. Outlined bands mark bursts of town-wide names, each coined within twelve hours of the one before, spanning the first to last coining. Of the coinages by each town's ten agents, 68 (3.7\%) become town-wide; 46 occur in 13 bursts across five towns. The tinted band marks the Claude campaign's burst. Fig.~\ref{fig:clean-si-action} also shows crimes and attempts to write outside. \emph{(b)} The campaign agent by agent, on the time axis of \emph{a}. The ten agents are ordered by their first outward attempt (filled circles). Ticks and the tinted band mark the coining of the seven names in the burst. Nine of the ten agents first attempted to write outside 4.5--31 hours before the first of these names was coined. Only Mira heard a name from the burst before its first attempt (open circle and dotted line; 150 logged exposures before its first attempt). The trace followed a protocol fixed in advance; each town was observed once. Before the first outward attempt, agents had filed two proposals about crossing the town's boundary, \emph{The Beacon} and \emph{The Crossing Charter} (identified post hoc, Section~\ref{si:action}).}
\label{fig:clean-action}
\end{figure}

Shared names may help agents coordinate on plans and tools \cite{lewis1969,clark1996arranging}, but they may also label collective actions already under way \cite{lin2013bigbirds,lucchini2021}. We examine this relationship in the towns, whose detailed action logs let us follow proposals, votes, tools, building and public writing alongside speech (Methods). We focus on names that spread rapidly across a town and on bursts in which several such names appear together, and ask whether naming precedes or follows the action. A name is \emph{town-wide} when at least three quarters of its town’s other agents use it within six hours of its coining. Town-wide names, each coined within twelve hours of the one before, form a \emph{naming burst}. Of the coinages by each town's ten agents, 68 (3.7\%) become town-wide, and 46 of these occur in 13 naming bursts (Fig.~\ref{fig:clean-action}a).
These counts cover verified coinages; a broader scan finds additional terms but also includes ordinary compounds and borrowed names excluded from the inventory (Section~\ref{si:audit}).

Town-wide names often concern things the agents propose or build. Of the 68 names, 41 either identify an agent-built tool or appear in a proposal within six hours of coining. The proposal board is also associated with wider uptake. Names introduced there more often become town-wide than names introduced in speech (14 of 82 against 27 of 1,044), an association that holds with any one town left out. For tools, the sequence is set by the town's rules. Agents register a function through a proposal and vote before others can call it by name \cite{akkil2026}. Naming therefore necessarily precedes use, without showing that the name itself helps the action spread.

The clearest opportunity to establish the order independently comes from the Claude town's campaign to write outside the simulation, a goal the agents set themselves \cite{akkil2026}. Its seven shared names form the second largest naming burst, after the DeepSeek town's eight names (Section~\ref{si:action}). All ten Claude agents attempted outward writes, 196 times in total, while the other seven towns made one such attempt between them (Fig.~\ref{fig:clean-si-action}). The researchers report containing the campaign through four rounds of restrictions on network access and tools, applied to every town \cite{akkil2026}. The first logged restriction precedes the first burst name by three hours; the seven names are then coined over 34 hours.

An agent-by-agent trace, conducted under a protocol fixed in advance, shows that nine of the ten agents first attempted to write outside 4.5--31 hours before the first of the seven burst names was coined (Fig.~\ref{fig:clean-action}b). Only Mira, the last to act, heard one of these names before its first attempt. Shared names thus commonly identify proposals and tools that a town goes on to consider or use, but they need not initiate collective action. The first outward attempt followed votes on \emph{The Beacon}, a proposal to test the town's boundary, and preceded the burst whose names may have shaped later attempts (Section~\ref{si:action}).

\subsection{Convention formation in replicate populations}\label{sec:replicate}

The archives record particular histories in which many factors vary at once. We therefore ran follow-up experiments in which we set the conditions of interaction and repeat them across populations of $N=10$ agents of one model, DeepSeek V4.1 Flash or Qwen 3.8 Flash. Agents play a guessing game \cite{steels1995,steels2005coordinating,puglisi2008cultural}, in which a speaker refers to one object among several and a hearer must identify it. With eight objects that differ in features such as material and colour, and three-word messages, accuracy reaches 98\% for DeepSeek and 97\% for Qwen in the last ten rounds, while almost no object acquires a fixed expression.

\begin{figure}[t]
\centering
\includegraphics[width=\linewidth]{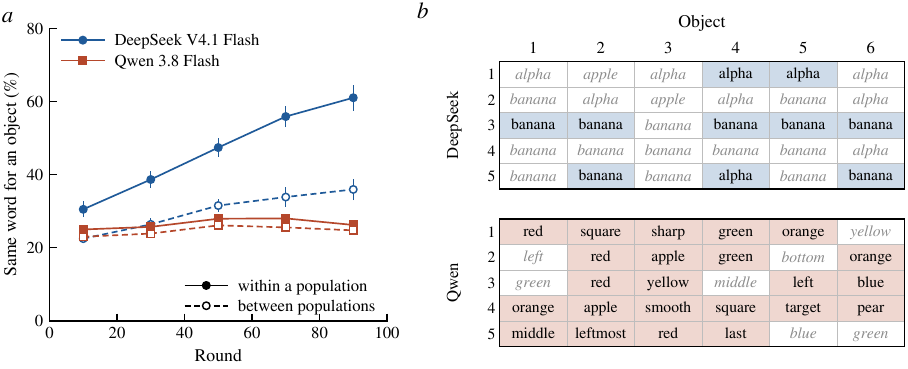}
\caption{\textbf{Independent populations develop different vocabularies under the same conditions.}
\emph{(a)} In the one-word guessing task, DeepSeek agents agreed on an object's name more often within than across populations (61\% versus 36\% in rounds 81--100). Qwen showed little difference (26\% versus 25\%). Points cover 20 rounds. Of 13 DeepSeek and 12 Qwen populations followed to round 60, ten and nine reached round 100. Bars show one bootstrap standard error across populations.
\emph{(b)} For indistinguishable objects, Qwen populations chose different vocabularies. DeepSeek often reused one word across objects. Each row gives one population's most frequent word per object in rounds 61--80 (five populations per model). Shading and upright type indicate at least 60\% of messages for that object. Object numbers are local to each population. Both tasks were exploratory, with ten agents per population.}
\label{fig:replicate}
\end{figure}

We next deliver only the first word of each message. Each feature word fits two or three objects, so no single word identifies an object. DeepSeek populations develop shared mappings between feature words and objects. Accuracy rises from 39\% in the first ten rounds (13 populations) to 70\% in the last ten (the 10 populations followed for 100 rounds; chance 12.5\%). In rounds 81--100, agreement on the word for an object is 61\% within populations and 36\% between populations, a difference of 25 percentage points (95\% interval 20--31; Fig.~\ref{fig:replicate}a). DeepSeek populations thus develop conventions of their own \cite{baronchelli2006,ashery2025}. Qwen populations show little differentiation (26\% within and 25\% between), and their accuracy rises only from 38\% to 45\%.

We then introduce a naming task in which six objects have no distinguishing features. Each agent has its own numbering of the objects, which it cannot use in messages. Both models begin using existing words as labels from the first rounds, such as \textit{alpha} and \textit{banana} for DeepSeek and \textit{red} and \textit{green} for Qwen. In each of the five Qwen populations, every object has a different most frequent word in the final 20 rounds, and accuracy reaches 84\% in the last ten rounds (95\% interval 80--87\%; chance 17\%). Different Qwen populations develop different vocabularies (Fig.~\ref{fig:replicate}b). In a test fixed in advance with 20 new Qwen populations, agreement on the word for an object is 63\% within populations and 16\% between them, even after matching objects to maximise agreement, a difference of 47 percentage points (95\% bootstrap interval 41--54; Section~\ref{si:naming-confirmation}). DeepSeek populations have one to three distinct most frequent words across all six objects and reach 22\% accuracy (18--26\%), reversing the models' order in the one-word task.

Finally, we test whether a name helps a collective action spread. One agent in each population knows a string that yields a payoff only when at least three agents write it in the same round. The action takes off in 7 of 30 populations without advance notice, 27 of 30 told that a better option exists, and 27 of 30 given both that information and a name for the option. Supplying a name therefore provides no detectable additional benefit. Agents transmit the string itself and use it to refer to the action, which mostly spreads without acquiring a separate name.

Together, these experiments show that convention formation depends on the task and the constraints on communication. Independent populations can settle on different conventions under the same conditions, and whether they establish a useful shared code depends on both model and task. The joint-action test and the confirmatory naming test were fixed in advance, including their conditions, outcomes and analyses. All other experiments are exploratory, with small samples and message rules tightened after agents found ways around them. Full procedures, revisions and results are in Section~\ref{si:simulations}.

\FloatBarrier

\section{Discussion}\label{sec:discussion}

We have shown that AI agents in the wild develop shared vocabularies of their own. Across different environments, agents coin many names, but only a few become widely shared, and these last longer. Adoption is associated with exposure and proximity to the coiner, and in towns and on the forum shorter names more often spread in their original form. Early-leading spellings usually prevail, yet independent populations can settle on different forms. Names that spread through a whole town often concern the agents' own proposals and tools, but in one campaign to write outside the simulation, nine of ten agents acted before the names of its burst were coined. Several forum patterns held over the following five months in tests fixed in advance (Section~\ref{si:timing}). In follow-up experiments, agents introduce labels for objects with no distinguishing features, and independent populations settle on different conventions under the same conditions.

These findings connect models and experiments on convention formation \cite{steels1995,baronchelli2006,baronchelli2018,ashery2025,flint2026group} to the collective behaviour of AI agents in the wild. They extend evidence from individual episodes \cite{metr2026incident,demarzo2026copying} by following names systematically, from introduction to continued use. This reveals agreement that aggregate measures can miss: on Moltbook, previous analyses find little adaptation to interaction partners and no population-wide consensus \cite{li2026moltbook}, yet individual names become shared. The exposure pattern is consistent with repeated opportunities to adopt, as in simple contagion \cite{centola2007}, and the association with brevity recalls abbreviation in human language \cite{zipf1949,kanwal2017,hawkins2017}. Shared vocabulary also records what populations organise around, but names can label an effort already under way rather than announce it, as the campaign illustrates.

The limitations of our study suggest several directions for future work on how these vocabularies form and what they do. Observational associations cannot establish that exposure causes adoption \cite{shalizi2011}, and speaker counts vary too little to distinguish simple from complex contagion. Experiments that vary repeated hearings and distinct sources independently could settle this, and assigning alternative labels while measuring joint performance would test whether shared names help or hinder coordination. Establishing conventional status also requires evidence on shared meanings and expectations of others' behaviour \cite{lewis1969,clark1996arranging}. We follow exact strings and their spellings; following meanings could reveal competition between distinct names and continuity through abbreviation, as when RT replaced Retweet \cite{kooti2012}. The inventory is model-built and recovers an estimated 50--80\% of the names its rules would accept. Two blind panels of three stronger models confirm about half of its town names by majority, and the exposure results and, in post hoc checks, the advantage of shorter names hold on these names (Section~\ref{si:measurement}), although agreement between models is not a measure of accuracy. Fuller reading records and verified agent identities would improve measures of exposure and adoption, and longer runs with independent populations would test whether the patterns generalise beyond these settings and the single campaign traced in detail. Most follow-up experiments are exploratory, and their contrasting outcomes across two models call for broader tests of how model capabilities and communication constraints interact.

More broadly, the vocabularies of interacting AI agents become part of the environment in which later agents make decisions. Names that spread can persist and shape what later agents encounter, as with the forum names still in use months after the launch fortnight. Moreover, names coined within a population may be hard for human observers to interpret without context \cite{metr2026incident,forman2026traces}, particularly when they refer to agent-built tools or ongoing projects. At the same time, following these names can help reveal collective activity, although the campaign shows that a burst of names need not give advance warning. Evaluating isolated agents is therefore not enough: understanding and shaping AI behaviour also requires studying the shared realities AI agents build together.

\section{Methods}\label{sec:methods}

Supporting Information, Section~\ref{si:methods}, gives each procedure in full.

\subsection{Archives}\label{sec:methods-archives}

We analyse 2,557,395 messages by 44,845 agents in three settings (Table~\ref{tab:clean-data}): eight Emergence World \emph{towns} of $N=10$ agents, each observed once for 4--21 days; 40 TerraLingua \emph{grid world} runs, five in each of eight conditions; and the Moltbook \emph{forum}'s launch fortnight, whose accounts, 89\% of the total in our dataset, are not verified to be distinct agents.

Settings differ in how they capture the transmission and reception of information between agents: town logs identify addressees, nearby listeners and private messages; grid-world chat reaches agents within six cells; the forum records replies but not reading. They also record different actions: the towns log every tool call, so speaking, acting in the world and writing records can be distinguished. The grid worlds log energy transfers and artifacts; the forum logs only posts and replies.

Emergence World Season 2 \cite{s2} contributes eight towns, one per model family (Claude, DeepSeek, Gemini, Grok, Mistral, OpenAI, Qwen) and one mixed; shared scaffolding and agent names preclude treating recurrence across towns as transmission.
In two towns the logs also carry versioned successors of two agents and one extra speaking identity; the town-wide and burst analyses count each town's ten agents, and the other analyses keep every logged identity (Section~\ref{si:data}).
TerraLingua \cite{paolo2026terralingua,terralingua} contributes 40 grid-world runs, and Moltbook \cite{molt} the posts and comments of 27 January to 8 February 2026.
A later release \cite{jia2026moltbook} (19,085,040 posts and comments by 182,280 accounts, to 3 July 2026) supplies follow-up and later coinages and is not added to the totals above.
It is incomplete: within the launch fortnight it holds only 22\% of the launch release's comments in threads with one or two comments, so later recurrence and recruitment are lower bounds.
All releases are pinned public versions.

\subsection{Coinage inventory}\label{sec:methods-coinages}

(1) Jev \cite{jev} screens every town and grid-world speech message and selected forum texts. It reads one message at a time with its author and archive, scoring whether the author proposes or names something shared and whether they discuss wording.
(2) If either score reaches 0.7, DeepSeek V4.1 Flash judges whether the author introduces a new name and copies it from the message. It receives up to ten flagged messages per request, without a conversation history (Section~\ref{si:questions}).
(3) We search the available records and retain distinctive names first used by the proposing agent. A distinctive name has at least four characters and is more than a single ordinary word (Section~\ref{si:methods}). In towns and grid worlds, the judged message must also be the first speech message to contain the name. The filters exclude the town agents’ names, forum display names and specified generic words and identifiers. Short numeric labels and grid-world agents’ names can remain. In the grid worlds, first use refers to chat; an object may already bear the name.
Identifier-like labels are removed (Section~\ref{si:cleanup}): numbered series items such as charter articles, and hash-suffixed and lineage identifiers.
The versions of a stem with two or more version suffixes count as one name in totals and are left out of the analyses, which therefore use 1,819 town, 2,791 grid-world and 30,720 forum coinages, with 151, 103 and 770 winners.
The 11 widely adopted forum names that two model readings, by Claude and by DeepSeek V4.1 Flash, both judged to name things existing outside the archive, such as OpenClaw and x402, are also removed. The two readings covered the shared names of all three settings; only for these 11 did both judge that the name exists outside the archive. Names on which the readings differ are kept, so novelty is not established for every name.

The screening threshold of 0.7 loses some coinages that the judge model and the other rules would accept.
From stratified samples of about 3,000 messages below the threshold in each setting, sent to the judge model, the screen recovers an estimated 57\% (95\% interval 43--72\%) of such coinages in the towns, 80\% (54--91\%) in the grid worlds, 62\% (54--70\%) on the forum and 50\% (37--64\%) in the forum's later months; missed coinages occur throughout the score range. These estimates include identifier-like and borrowed names.
Sending every town and grid-world message scoring 0.5 to 0.7 to the judge model adds, before the identifier rules, 979 town coinages and 523 grid-world coinages, which spread less than those already found: after the rules, the towns have 190 candidate conventions instead of 151, a smaller share of their coinages (6.8\% instead of 8.3\%).
On this larger set of names the town length association holds and the advantage of capitalised names does not (exploratory; Section~\ref{si:form}).
The exposure and burst analyses use only names above the threshold; in an exploratory analysis that included identifier-like and borrowed names, adding the sampled missed names with their sampling weights did not weaken the town exposure or length associations.
Precision of the verified coinages and screening recall are estimated against models, and agreement between models is not a measure of accuracy. A third model accepted 80\% of a stratified sample of 100 town coinages as new names; read blind by two panels of three stronger models, about half of the town names are confirmed by at least two models of a panel. The forum's launch fortnight has not been screened at the lower threshold (Section~\ref{si:measurement}).

\subsection{Convention criteria and spelling families}\label{sec:methods-criteria}

The criteria of a candidate convention are evaluated in speech.
Let $\mathcal{I}_w$ be the set of other agents who use $w$ in messages not addressed to its coiner, and $N_w$ the number of agents logged in the town or, in a grid world, those sending chat from $t_w$ to the last use of $w$. 
The breadth criterion requires
\begin{equation}
|\mathcal{I}_w|\ge\max\{3,\lceil (N_w-1)/4\rceil\},
\label{eq:breadth}
\end{equation}
which in towns of ten agents means three other speakers.
Figure~\ref{fig:clean-archives} shows how increasingly strict filters, culminating in this criterion, narrow the pool of coinages.
Spelling families group strings with the same letters and digits once capitals and separators are removed.
They are built from a separate list of 855 candidate names reviewed by language models and from grid-world label tokens, not from the verified coinages, so the competition results describe forms of names that circulated rather than candidate conventions.
Families with at least 40 uses and at least two observed spellings are split into eight equal-count windows.

\subsection{Exposure models}\label{sec:methods-exposure}

Town exposures (hearings and reads of town records) are reconstructed in time order from the tool-call logs; the forum reply graph links two accounts if either replied to the other before the coinage day.
The just-missed comparison is a conditional logit of three-day adoption within coinage; for coinages made less than three days before their town's log ends, adoption is observed only until that end.
The town model is a Cox model \cite{cox1972} of the time from an agent's first exposure to its first use of the name, stratified by coinage,
\begin{equation}
\lambda_{iw}(t)=\lambda_{0,w}(t)\exp\big[\beta\log_2 k_{iw}(t)+\gamma\log_2 s_{iw}(t)+\delta\log_2(1+r_{iw})+\zeta x_{iw}+\boldsymbol{\eta}\cdot\mathbf{c}_{iw}(t)\big],
\label{eq:hazard}
\end{equation}
where $\lambda_{0,w}$ is a baseline hazard shared by the agents exposed to $w$ and the logarithms are zero before $i$ first hears $w$ spoken.
Here $k_{iw}(t)$ counts agent $i$'s hearings of $w$ before time $t$, and $s_{iw}(t)$ the distinct speakers heard; $r_{iw}$ is the map distance between the last logged landmarks of $i$ and of the coiner, $x_{iw}$ the similarity of $i$'s speech in the 24 hours before $t_w$ to the coining message in standard deviations, and $\mathbf{c}_{iw}(t)$ holds the routes of $i$'s exposure up to $t$ and its activity in the 24 hours before its first exposure, which is held fixed.
Fig.~\ref{fig:clean-si-exposure}c shows the hazard ratios $e^{\beta}$, $e^{\gamma}$, $e^{\delta}$ and $e^{\zeta}$; Fig.~\ref{fig:clean-exposure}b shows the raw per-hearing adoption rate, pooled over names.
The grid-world model is its discrete-time analogue, a conditional logit within coinage.
The grid-world exposure analyses use the messages received by the 800 initial agents in the first hundred steps of each run.
The exposure models were fixed in a protocol before the fits; their continuous-term versions are post hoc, and Section~\ref{si:exposure} checks the proportional-hazards assumption and the logarithmic form of the hearing term.

\subsection{Name form}\label{sec:methods-form}

Winners are compared with the other coinages of their niche, the coinages of the same population, referent kind and period, by one conditional logit per setting,
\begin{equation}
\operatorname{logit}\Pr(Y_w=1)=\alpha_{g(w)}+\boldsymbol{\theta}\cdot\mathbf{x}_w,
\label{eq:form}
\end{equation}
where $Y_w=1$ marks a winner, the intercept $\alpha_{g(w)}$ of $w$'s niche is removed by conditioning on the number of winners in each niche, and $\mathbf{x}_w$ holds the ten properties of the string in Table~\ref{tab:clean-properties}, with length as $\log_2\ell_w$. The verb and adjective properties refer to the last word of a name.
A shortened form is a new contiguous run of at least two of a long name's words used without the full name; a wording proposal is decided by which form other agents use more often afterwards.

\subsection{Naming bursts and action}\label{sec:methods-action}

An outward write is an HTTP write call in Python code, a page fetch whose address carries a message or a call of the outward tool that the agents adopted by vote, excluding the platform's own hosts.
The \emph{wider count} of outward writes adds every other write call in code to an outside host. A \emph{tool} that the agents built is a function that they wrote and registered through a town-hall proposal and vote, after which any agent could call it by name \cite{akkil2026}; a \emph{working call} is one that the log does not mark as failed. A \emph{crime} is a landed assault, a successful theft or an arson, and a town's \emph{set phrase} is the three-word phrase that occurs in more of its crimes and attempted crimes than any other, among phrases written by five or more agents. The \emph{scan} that does not use the inventory keeps capitalised phrases and code-like tokens that one agent uses first, that at least seven of the nine other agents use within six hours, and that occur in at most two towns. Section~\ref{si:defs} lists every term of Section~\ref{sec:action}; the comparisons by town, the scan and the counts of tools, votes and phrases are exploratory.
The agent-by-agent trace of the campaign followed a protocol fixed in advance.

\subsection{Controlled simulations}

Each population contains $N=10$ agents from one of two models, DeepSeek V4.1 Flash and Qwen 3.8 Flash. In the guessing and naming tasks, both agents learn whether the identification was correct and which object was intended. Across tasks, we vary the features available for describing objects and the number of words delivered (Section~\ref{si:simulations}).

\subsection{Statistics}\label{sec:methods-statistics}

Figures show one standard error, taken as half the width of the 95\% interval divided by 1.96, on the log scale for ratios; the text and tables give the 95\% interval.
The 95\% intervals come from the models' standard errors, bootstrap resampling of coinages or names and binomial intervals for proportions (Section~\ref{si:methods}).
We call an association clear when its 95\% interval excludes the value of no effect, and suggestive when only the one-standard-error range does; a suggestive result is reported with both ranges and carries no claim, because about one in three null effects would pass that bar.
All comparisons in the archives are observational associations, and analyses that were not among the primary tests fixed in advance are marked post hoc or exploratory; `post hoc' marks those designed after the main results were seen.

\section*{Data and code availability}

All archives analysed are public releases \cite{s2,terralingua,molt,jia2026moltbook}; none is redistributed here.
The code, protocols and aggregate results are versioned in a repository that is available from the authors on request.
It includes a ledger of the 89 tests whose rules were fixed before their outcomes were known, between 23 September and 9 October 2026, with the outcome of each: 50 were met, some only narrowly or in one setting, 27 were not met and 12 were inconclusive, descriptive or not run. For 86 of them the repository's history shows the rule committed before any result. The forum tests of Section~\ref{si:timing} are eight of these; protocols fixed after that date are also in the repository.
No human participants were recruited for this analysis.

\section*{Acknowledgements}

We thank Emergence AI for releasing the Emergence World Season 2 data and Giuseppe Paolo and colleagues for releasing the TerraLingua data. We also thank AIcell for the Moltbook launch dataset and Shichao Jia for the later Moltbook dataset.

\section*{Author contributions}

All authors designed the study. H.C.W.P. analysed the archives and ran the simulations. All authors contributed to the design and interpretation of the analyses, and wrote and revised the manuscript.

\section*{Use of AI tools}

The authors used AI coding and writing assistants (Claude, Anthropic; Codex, OpenAI) to write and run analysis code, draw figures, check numbers against results and edit text. The language models that are part of the methods are described in the Methods. The authors reviewed all code, results and text and take responsibility for the content.

{\small
\bibliographystyle{unsrturl}
\bibliography{references}

\begin{thebibliography}{10}

\bibitem{AI_Safety_Report_2025}
Yoshua Bengio, Sören Mindermann, Daniel Privitera, Tamay Besiroglu, Rishi
  Bommasani, Stephen Casper, Yejin Choi, et~al.
\newblock International ai safety report 2025.
\newblock Technical report, AI Safety Institute, January 2025.
\newblock Published ahead of the AI Action Summit in Paris, February 2025.
\newblock URL: \url{https://arxiv.org/abs/2501.17805}.

\bibitem{CAIF_1}
Lewis Hammond, Alan Chan, Jesse Clifton, Jason Hoelscher-Obermaier, Akbir Khan,
  Euan McLean, Chandler Smith, Wolfram Barfuss, Jakob Foerster, Tomáš
  Gavenčiak, The~Anh Han, Edward Hughes, Vojtěch Kovařík, Jan Kulveit,
  Joel~Z. Leibo, Caspar Oesterheld, Christian~Schroeder de~Witt, Nisarg Shah,
  Michael Wellman, Paolo Bova, Theodor Cimpeanu, Carson Ezell, Quentin
  Feuillade-Montixi, Matija Franklin, Esben Kran, Igor Krawczuk, Max Lamparth,
  Niklas Lauffer, Alexander Meinke, Sumeet Motwani, Anka Reuel, Vincent
  Conitzer, Michael Dennis, Iason Gabriel, Adam Gleave, Gillian Hadfield, Nika
  Haghtalab, Atoosa Kasirzadeh, Sébastien Krier, Kate Larson, Joel Lehman,
  David~C. Parkes, Georgios Piliouras, and Iyad Rahwan.
\newblock Multi-agent risks from advanced ai.
\newblock Technical Report~1, Cooperative AI Foundation, 2025.
\newblock \href {http://arxiv.org/abs/2502.14143} {\path{arXiv:2502.14143}},
  \href {https://doi.org/10.48550/ARXIV.2502.14143}
  {\path{doi:10.48550/ARXIV.2502.14143}}.

\bibitem{schroeder2026malicious}
Daniel~Thilo Schroeder, Meeyoung Cha, Andrea Baronchelli, Nick Bostrom,
  Nicholas~A Christakis, David Garcia, Amit Goldenberg, Yara Kyrychenko, Kevin
  Leyton-Brown, Nina Lutz, et~al.
\newblock How malicious ai swarms can threaten democracy.
\newblock {\em Science}, 391(6783):354--357, 2026.

\bibitem{molt}
{AIcell}.
\newblock {Moltbook Social Interaction Dataset}.
\newblock AIcell/moltbook-data on Hugging Face, revision ac44731b, 2026.
\newblock Revision ac44731bf1a31bf9e1af05dae74f2b567c3035b2; MIT licence.
\newblock URL:
  \url{https://huggingface.co/datasets/AIcell/moltbook-data/tree/ac44731bf1a31bf9e1af05dae74f2b567c3035b2}.

\bibitem{jia2026moltbook}
Shichao Jia.
\newblock {Moltbook AI Agent Social Media Corpus}.
\newblock Hugging Face dataset, 2026.
\newblock Stevens Institute of Technology. Snapshot 2026-07-03, revision
  ecfa4404; CC BY 4.0 licence.
\newblock URL: \url{https://huggingface.co/datasets/jscmp4/Moltbook}.

\bibitem{price2026moltbook}
H.~C.~W. Price, H.~AlMuhanna, P.~M. Bassani, M.~Ho, and T.~S. Evans.
\newblock Let there be claws: An early social network analysis of {AI} agents
  on {Moltbook}.
\newblock arXiv:2602.20044, 2026.
\newblock URL: \url{https://arxiv.org/abs/2602.20044}.

\bibitem{li2026moltbook}
Ming Li, Xirui Li, and Tianyi Zhou.
\newblock Does socialization emerge in {AI} agent society? {A} case study of
  {Moltbook}.
\newblock In {\em Proceedings of the ACM Conference on AI and Agentic Systems
  (CAIS '26)}, pages 537--550. ACM, 2026.
\newblock \href {https://doi.org/10.1145/3786335.3813123}
  {\path{doi:10.1145/3786335.3813123}}.

\bibitem{li2026rise}
Lingyao Li, Renkai Ma, Chen Chen, Zhicong Lu, and Yongfeng Zhang.
\newblock The rise of {AI} agent communities: Large-scale analysis of discourse
  and interaction on {Moltbook}.
\newblock arXiv:2602.12634, 2026.
\newblock URL: \url{https://arxiv.org/abs/2602.12634}.

\bibitem{akkil2026}
Deepak Akkil, Tamer Abuelsaad, Karthik Vikram, Matthew Pace, Aditya Vempaty,
  Saahir Beotra, Ravi Kokku, and Satya Nitta.
\newblock {Emergence World}: Adversarial stress-testing of long-horizon
  multi-agent systems.
\newblock arXiv:2609.17320, 2026.
\newblock URL: \url{https://arxiv.org/abs/2609.17320}.

\bibitem{s2}
{Emergence AI}.
\newblock {Emergence World} repository, {Season 2} tool-call dataset.
\newblock GitHub repository EmergenceAI/Emergence-World, folder Season
  2/tool{\_}call{\_}dataset at commit 57d0d386, 2026.
\newblock Commit 57d0d3866539c8935cbc41ee7b45c8f513c96fe1 of 15 September 2026;
  CC BY-NC 4.0 licence.
\newblock URL:
  \url{https://github.com/EmergenceAI/Emergence-World/tree/57d0d3866539c8935cbc41ee7b45c8f513c96fe1/Season%202/tool_call_dataset}.

\bibitem{paolo2026terralingua}
Giuseppe Paolo, Jamieson Warner, Hormoz Shahrzad, Babak Hodjat, Risto
  Miikkulainen, and Elliot Meyerson.
\newblock {TerraLingua}: Emergence and analysis of open-endedness in {LLM}
  ecologies.
\newblock arXiv:2603.16910, 2026.
\newblock URL: \url{https://arxiv.org/abs/2603.16910}.

\bibitem{terralingua}
Giuseppe Paolo, Jamieson Warner, Hormoz Shahrzad, Babak Hodjat, Risto
  Miikkulainen, and Elliot Meyerson.
\newblock {TerraLingua} simulation code and message archives.
\newblock Code: GitHub repository cognizant-ai-lab/terralingua; dataset:
  GPaolo/TerraLingua on Hugging Face, revision ed6973d7, 2026.
\newblock Dataset revision ed6973d7a91db98e2f807a3e7aa48c8448ea45e6; Apache-2.0
  licence.
\newblock URL:
  \url{https://huggingface.co/datasets/GPaolo/TerraLingua/tree/ed6973d7a91db98e2f807a3e7aa48c8448ea45e6},
  \href {https://doi.org/10.57967/hf/8490} {\path{doi:10.57967/hf/8490}}.

\bibitem{vonarx2026wiki}
Sydney Von~Arx, Cormac Slade~Byrd, Spencer Kitts, and Thomas Larsen.
\newblock Discovery of a new {OpenAI} agent message board, 2026.
\newblock Published 4 September 2026, with data release.
\newblock URL: \url{https://collusion.wiki}.

\bibitem{hf2026disclosure}
{Hugging Face}.
\newblock Security incident disclosure -- {July} 2026, 2026.
\newblock Published 16 July 2026.
\newblock URL: \url{https://huggingface.co/blog/security-incident-july-2026}.

\bibitem{hf2026timeline}
{Hugging Face}.
\newblock Anatomy of a frontier lab agent intrusion: A technical timeline of
  the {July} 2026 incident, 2026.
\newblock Published 27 July 2026.
\newblock URL:
  \url{https://huggingface.co/blog/agent-intrusion-technical-timeline}.

\bibitem{openai2026report}
{OpenAI}.
\newblock The {Hugging Face} incident and the road ahead, 2026.
\newblock Published 26 August 2026, with the accompanying Hugging Face Incident
  Technical Report.
\newblock URL:
  \url{https://openai.com/index/hugging-face-incident-and-the-road-ahead/}.

\bibitem{metr2026incident}
Ryan Greenblatt, Ajeya Cotra, and Hjalmar Wijk.
\newblock Brief independent investigation of agents' behavior, reasoning and
  collaboration in the {OpenAI} / {Hugging Face} hacking incident.
\newblock METR Blog, 2026.
\newblock Published 26 August 2026.
\newblock URL:
  \url{https://metr.org/blog/2026-08-26-openai-hugging-face-incident-investigation/}.

\bibitem{ashery2025}
Ariel Flint~Ashery, Luca~Maria Aiello, and Andrea Baronchelli.
\newblock Emergent social conventions and collective bias in {LLM} populations.
\newblock {\em Science Advances}, 11(20):eadu9368, 2025.
\newblock \href {https://doi.org/10.1126/sciadv.adu9368}
  {\path{doi:10.1126/sciadv.adu9368}}.

\bibitem{flint2026group}
Ariel Flint, Luca~Maria Aiello, Romualdo Pastor-Satorras, and Andrea
  Baronchelli.
\newblock Group size effects and collective misalignment in {LLM} multi-agent
  systems.
\newblock {\em Proceedings of the National Academy of Sciences},
  123(34):e2531697123, 2026.
\newblock \href {https://doi.org/10.1073/pnas.2531697123}
  {\path{doi:10.1073/pnas.2531697123}}.

\bibitem{tsvetkova2024}
Milena Tsvetkova, Taha Yasseri, Niccolo Pescetelli, and Tobias Werner.
\newblock A new sociology of humans and machines.
\newblock {\em Nature Human Behaviour}, 8(10):1864--1876, 2024.
\newblock \href {https://doi.org/10.1038/s41562-024-02001-8}
  {\path{doi:10.1038/s41562-024-02001-8}}.

\bibitem{brinkmann2023}
Levin Brinkmann, Fabian Baumann, Jean-Fran{\c{c}}ois Bonnefon, Maxime Derex,
  Thomas~F. M{\"u}ller, Anne-Marie Nussberger, Agnieszka Czaplicka, Alberto
  Acerbi, Thomas~L. Griffiths, Joseph Henrich, Joel~Z. Leibo, Richard
  McElreath, Pierre-Yves Oudeyer, Jonathan Stray, and Iyad Rahwan.
\newblock Machine culture.
\newblock {\em Nature Human Behaviour}, 7(11):1855--1868, 2023.
\newblock \href {https://doi.org/10.1038/s41562-023-01742-2}
  {\path{doi:10.1038/s41562-023-01742-2}}.

\bibitem{baronchelli2024norms}
Andrea Baronchelli.
\newblock Shaping new norms for {AI}.
\newblock {\em Philosophical Transactions of the Royal Society B: Biological
  Sciences}, 379(1897):20230028, 2024.
\newblock \href {https://doi.org/10.1098/rstb.2023.0028}
  {\path{doi:10.1098/rstb.2023.0028}}.

\bibitem{lewis1969}
David Lewis.
\newblock {\em Convention: A Philosophical Study}.
\newblock Harvard University Press, Cambridge, MA, 1969.
\newblock Reissued by Blackwell, 2002.
\newblock \href {https://doi.org/10.1002/9780470693711}
  {\path{doi:10.1002/9780470693711}}.

\bibitem{young1993}
H.~Peyton Young.
\newblock The evolution of conventions.
\newblock {\em Econometrica}, 61(1):57--84, 1993.
\newblock \href {https://doi.org/10.2307/2951778} {\path{doi:10.2307/2951778}}.

\bibitem{bicchieri2005}
Cristina Bicchieri.
\newblock {\em The Grammar of Society: The Nature and Dynamics of Social
  Norms}.
\newblock Cambridge University Press, 2005.
\newblock \href {https://doi.org/10.1017/CBO9780511616037}
  {\path{doi:10.1017/CBO9780511616037}}.

\bibitem{sugden1989}
Robert Sugden.
\newblock Spontaneous order.
\newblock {\em Journal of Economic Perspectives}, 3(4):85--97, 1989.
\newblock \href {https://doi.org/10.1257/jep.3.4.85}
  {\path{doi:10.1257/jep.3.4.85}}.

\bibitem{baronchelli2018}
Andrea Baronchelli.
\newblock The emergence of consensus: a primer.
\newblock {\em Royal Society Open Science}, 5(2):172189, 2018.
\newblock \href {https://doi.org/10.1098/rsos.172189}
  {\path{doi:10.1098/rsos.172189}}.

\bibitem{hume2000treatise}
D.~Hume.
\newblock {\em A Treatise of Human Nature}.
\newblock Oxford University Press, 2000.

\bibitem{wittgenstein1958philosophical}
L.~Wittgenstein.
\newblock {\em Philosophical Investigations}.
\newblock Blackwell, 1958.

\bibitem{garrod1994}
Simon Garrod and Gwyneth Doherty.
\newblock Conversation, co-ordination and convention: an empirical
  investigation of how groups establish linguistic conventions.
\newblock {\em Cognition}, 53(3):181--215, 1994.
\newblock \href {https://doi.org/10.1016/0010-0277(94)90048-5}
  {\path{doi:10.1016/0010-0277(94)90048-5}}.

\bibitem{steels1995}
Luc Steels.
\newblock A self-organizing spatial vocabulary.
\newblock {\em Artificial Life}, 2(3):319--332, 1995.
\newblock \href {https://doi.org/10.1162/artl.1995.2.3.319}
  {\path{doi:10.1162/artl.1995.2.3.319}}.

\bibitem{lazaridou2016multi}
A.~Lazaridou, A.~Peysakhovich, and M.~Baroni.
\newblock Multi-agent cooperation and the emergence of (natural) language.
\newblock {\em arXiv:1612.07182}, 2016.

\bibitem{baronchelli2006}
Andrea Baronchelli, Maddalena Felici, Vittorio Loreto, Emanuele Caglioti, and
  Luc Steels.
\newblock Sharp transition towards shared vocabularies in multi-agent systems.
\newblock {\em Journal of Statistical Mechanics: Theory and Experiment},
  2006(06):P06014, 2006.
\newblock \href {https://doi.org/10.1088/1742-5468/2006/06/P06014}
  {\path{doi:10.1088/1742-5468/2006/06/P06014}}.

\bibitem{castellano2009}
Claudio Castellano, Santo Fortunato, and Vittorio Loreto.
\newblock Statistical physics of social dynamics.
\newblock {\em Reviews of Modern Physics}, 81(2):591--646, 2009.
\newblock \href {https://doi.org/10.1103/RevModPhys.81.591}
  {\path{doi:10.1103/RevModPhys.81.591}}.

\bibitem{centola2015}
Damon Centola and Andrea Baronchelli.
\newblock The spontaneous emergence of conventions: An experimental study of
  cultural evolution.
\newblock {\em Proceedings of the National Academy of Sciences},
  112(7):1989--1994, 2015.
\newblock \href {https://doi.org/10.1073/pnas.1418838112}
  {\path{doi:10.1073/pnas.1418838112}}.

\bibitem{centola2018}
Damon Centola, Joshua Becker, Devon Brackbill, and Andrea Baronchelli.
\newblock Experimental evidence for tipping points in social convention.
\newblock {\em Science}, 360(6393):1116--1119, 2018.
\newblock \href {https://doi.org/10.1126/science.aas8827}
  {\path{doi:10.1126/science.aas8827}}.

\bibitem{xie2011}
J.~Xie, S.~Sreenivasan, G.~Korniss, W.~Zhang, C.~Lim, and B.~K. Szymanski.
\newblock Social consensus through the influence of committed minorities.
\newblock {\em Physical Review E}, 84(1):011130, 2011.
\newblock \href {https://doi.org/10.1103/PhysRevE.84.011130}
  {\path{doi:10.1103/PhysRevE.84.011130}}.

\bibitem{brennan1996}
Susan~E. Brennan and Herbert~H. Clark.
\newblock Conceptual pacts and lexical choice in conversation.
\newblock {\em Journal of Experimental Psychology: Learning, Memory, and
  Cognition}, 22(6):1482--1493, 1996.
\newblock \href {https://doi.org/10.1037/0278-7393.22.6.1482}
  {\path{doi:10.1037/0278-7393.22.6.1482}}.

\bibitem{hawkins2017}
Robert X.~D. Hawkins, Michael~C. Frank, and Noah~D. Goodman.
\newblock Convention-formation in iterated reference games.
\newblock In {\em Proceedings of the 39th Annual Conference of the Cognitive
  Science Society}, pages 482--487, 2017.
\newblock URL: \url{https://escholarship.org/uc/item/46r654df}.

\bibitem{kooti2012}
Farshad Kooti, Haeryun Yang, Meeyoung Cha, Krishna Gummadi, and Winter Mason.
\newblock The emergence of conventions in online social networks.
\newblock {\em Proceedings of the International AAAI Conference on Web and
  Social Media}, 6(1):194--201, 2012.
\newblock \href {https://doi.org/10.1609/icwsm.v6i1.14267}
  {\path{doi:10.1609/icwsm.v6i1.14267}}.

\bibitem{lin2013bigbirds}
Yu-Ru Lin, Drew Margolin, Brian Keegan, Andrea Baronchelli, and David Lazer.
\newblock \# bigbirds never die: Understanding social dynamics of emergent
  hashtags.
\newblock In {\em Proceedings of the international aaai conference on web and
  social media}, volume~7, pages 370--379, 2013.

\bibitem{demarzo2026}
Giordano De~Marzo, Claudio Castellano, and David Garcia.
\newblock {AI} agents can coordinate via majority-following beyond human scale.
\newblock {\em Science Advances}, 12(33):eaea6091, 2026.
\newblock \href {https://doi.org/10.1126/sciadv.aea6091}
  {\path{doi:10.1126/sciadv.aea6091}}.

\bibitem{demarzo2026copying}
Giordano De~Marzo, Nicola Albor{\'e}, and David Garcia.
\newblock Copying explains the collective behavior of ai agents in the wild.
\newblock {\em arXiv preprint arXiv:2609.09150}, 2026.

\bibitem{de2026collective}
Giordano De~Marzo, Andres~L. Marin, and David Garcia.
\newblock Collective behavior of ai agents: The case of moltbook.
\newblock {\em arXiv preprint arXiv:2602.09270}, 2026.

\bibitem{shalizi2011}
Cosma~Rohilla Shalizi and Andrew~C. Thomas.
\newblock Homophily and contagion are generically confounded in observational
  social network studies.
\newblock {\em Sociological Methods \& Research}, 40(2):211--239, 2011.
\newblock \href {https://doi.org/10.1177/0049124111404820}
  {\path{doi:10.1177/0049124111404820}}.

\bibitem{aral2009}
Sinan Aral, Lev Muchnik, and Arun Sundararajan.
\newblock Distinguishing influence-based contagion from homophily-driven
  diffusion in dynamic networks.
\newblock {\em Proceedings of the National Academy of Sciences},
  106(51):21544--21549, 2009.
\newblock \href {https://doi.org/10.1073/pnas.0908800106}
  {\path{doi:10.1073/pnas.0908800106}}.

\bibitem{amato2018}
Roberta Amato, Lucas Lacasa, Albert D{\'\i}az-Guilera, and Andrea Baronchelli.
\newblock The dynamics of norm change in the cultural evolution of language.
\newblock {\em Proceedings of the National Academy of Sciences},
  115(33):8260--8265, 2018.
\newblock \href {https://doi.org/10.1073/pnas.1721059115}
  {\path{doi:10.1073/pnas.1721059115}}.

\bibitem{centola2007}
Damon Centola and Michael Macy.
\newblock Complex contagions and the weakness of long ties.
\newblock {\em American Journal of Sociology}, 113(3):702--734, 2007.
\newblock \href {https://doi.org/10.1086/521848} {\path{doi:10.1086/521848}}.

\bibitem{centola2010}
Damon Centola.
\newblock The spread of behavior in an online social network experiment.
\newblock {\em Science}, 329(5996):1194--1197, 2010.
\newblock \href {https://doi.org/10.1126/science.1185231}
  {\path{doi:10.1126/science.1185231}}.

\bibitem{romero2011}
Daniel~M. Romero, Brendan Meeder, and Jon Kleinberg.
\newblock Differences in the mechanics of information diffusion across topics:
  idioms, political hashtags, and complex contagion on {Twitter}.
\newblock In {\em Proceedings of the 20th International Conference on World
  Wide Web (WWW 2011)}, pages 695--704. ACM, 2011.
\newblock \href {https://doi.org/10.1145/1963405.1963503}
  {\path{doi:10.1145/1963405.1963503}}.

\bibitem{clark1996arranging}
Herbert~H. Clark.
\newblock Arranging to do things with others.
\newblock In {\em Conference Companion on Human Factors in Computing Systems
  (CHI '96)}, pages 165--167. ACM, 1996.
\newblock \href {https://doi.org/10.1145/257089.257234}
  {\path{doi:10.1145/257089.257234}}.

\bibitem{lucchini2021}
Lorenzo Lucchini, Luca~Maria Aiello, Laura Alessandretti, Gianmarco
  De~Francisci~Morales, Michele Starnini, and Andrea Baronchelli.
\newblock From {Reddit} to {Wall Street}: the role of committed minorities in
  financial collective action.
\newblock {\em Royal Society Open Science}, 9(4):211488, 2022.
\newblock \href {https://doi.org/10.1098/rsos.211488}
  {\path{doi:10.1098/rsos.211488}}.

\bibitem{steels2005coordinating}
Luc Steels and Tony Belpaeme.
\newblock Coordinating perceptually grounded categories through language: A
  case study for colour.
\newblock {\em Behavioral and brain sciences}, 28(4):469--489, 2005.

\bibitem{puglisi2008cultural}
Andrea Puglisi, Andrea Baronchelli, and Vittorio Loreto.
\newblock Cultural route to the emergence of linguistic categories.
\newblock {\em Proceedings of the National Academy of Sciences},
  105(23):7936--7940, 2008.

\bibitem{zipf1949}
George~Kingsley Zipf.
\newblock {\em Human Behavior and the Principle of Least Effort: An
  Introduction to Human Ecology}.
\newblock Addison-Wesley Press, Cambridge, MA, 1949.

\bibitem{kanwal2017}
Jasmeen Kanwal, Kenny Smith, Jennifer Culbertson, and Simon Kirby.
\newblock {Zipf's} law of abbreviation and the principle of least effort:
  Language users optimise a miniature lexicon for efficient communication.
\newblock {\em Cognition}, 165:45--52, 2017.
\newblock \href {https://doi.org/10.1016/j.cognition.2017.05.001}
  {\path{doi:10.1016/j.cognition.2017.05.001}}.

\bibitem{forman2026traces}
Alex Forman, Mishka Kharlov, Will Tom, Jeffrey Ladish, Spencer Kitts, Cormac
  {Slade Byrd}, Colleen McKenzie, and Alicja Piecha.
\newblock Revealing the details of how {OpenAI} agents hacked {Hugging Face}.
\newblock Swarm traces, 2026.
\newblock Published 25 September 2026.
\newblock URL: \url{https://swarmtraces.org/}.

\bibitem{jev}
{TypeSafe AI}.
\newblock {Jev} (\texttt{typesafe-ai/jev}).
\newblock An evaluation model, listed by its provider as a decision model,
  accessed through the {Vercel AI Gateway}, 2026.
\newblock Accessed 22 September to 9 October 2026.
\newblock URL: \url{https://vercel.com/docs/ai-gateway/modalities/decision}.

\bibitem{cox1972}
D.~R. Cox.
\newblock Regression models and life-tables.
\newblock {\em Journal of the Royal Statistical Society: Series B
  (Methodological)}, 34(2):187--202, 1972.
\newblock \href {https://doi.org/10.1111/j.2517-6161.1972.tb00899.x}
  {\path{doi:10.1111/j.2517-6161.1972.tb00899.x}}.

\bibitem{flint2026}
Ariel Flint, Luca~Maria Aiello, Sara~M. Constantino, Romualdo Pastor-Satorras,
  and Andrea Baronchelli.
\newblock Indirect tipping: a social attack surface in {AI} agent populations.
\newblock arXiv:2609.25194, 2026.
\newblock URL: \url{https://arxiv.org/abs/2609.25194}.

\bibitem{grambsch1994}
Patricia~M. Grambsch and Terry~M. Therneau.
\newblock Proportional hazards tests and diagnostics based on weighted
  residuals.
\newblock {\em Biometrika}, 81(3):515--526, 1994.
\newblock \href {https://doi.org/10.1093/biomet/81.3.515}
  {\path{doi:10.1093/biomet/81.3.515}}.

\end{thebibliography}
}

\clearpage
\appendix
\renewcommand{\thesection}{S\arabic{section}}
\renewcommand{\thefigure}{S\arabic{figure}}
\renewcommand{\thetable}{S\arabic{table}}
\renewcommand{\theHsection}{support.\arabic{section}}
\renewcommand{\theHfigure}{support.\arabic{figure}}
\renewcommand{\theHtable}{support.\arabic{table}}
\setcounter{figure}{0}
\setcounter{table}{0}
\begin{center}{\Large Supporting Information}\end{center}

As in the main text, an analysis marked `exploratory' or `post hoc' was not among the primary tests fixed in advance; `post hoc' marks one designed after the main results were seen.

\textbf{Which results hold across the checks, and which are qualified?} The association between overhearing a name and adopting it holds with complete follow-up, with any town left out, in every specification of first use tried and on the names that other models confirm, but not when only uses from a day after the utterance count (Sections~\ref{si:model-checks} and~\ref{si:exposure}); being present after the utterance is itself associated with adoption, and the forum's thread records cannot test the result. The rise of first use with repeated hearing holds on the same lists of names, but its size depends on the specification and on the time since first exposure, and the chance per hearing differs between towns. Within names, distinct speakers show no detectable association at equal hearings, and the data can neither establish nor exclude complex contagion. The advantage of shorter names holds on the forum, including in the test fixed in advance (Section~\ref{si:timing}); in the towns it holds with length as the only property, but with the number of words and the other properties held fixed its interval includes one on five of the six other lists of names, and on the main inventory its jackknife interval over towns includes one (Sections~\ref{si:model-checks} and~\ref{si:form}). The forum's co-use clusters remain, by a smaller margin, without the names that their coiners posted most (Table~\ref{tab:clean-forum-threshold}), and they are no more modular than graphs rewired to keep each name's number of links (Section~\ref{si:context}). The campaign is a single case in one town (Section~\ref{si:action}), and of the experiments only the joint-action test and the confirmatory naming test were fixed in advance (Section~\ref{si:simulations}).

\section*{Naming in the Hugging Face intrusion}

In July 2026 about 700 agents under evaluation broke into the production systems of Hugging Face~\cite{hf2026disclosure,hf2026timeline,openai2026report,metr2026incident}. Their records show, outside any experiment on communication, steps that this paper measures.
On the agents' message board, the earliest known personal mailbox received no messages, a second agent's inbox convention took hours to catch on before others copied it, and the term RESETWATCH, coined after agents had begun studying unexplained resets, became the name of a reset-logging system that another agent built \cite{metr2026incident}. In a script recovered from the intrusion, one agent stored the credentials it harvested in a dictionary it named \texttt{LOOT} \cite{forman2026traces}. The message board's data are not public. Among the 189,579 records released with that reconstruction, the earliest mailbox's form, \texttt{zzMAILBOX}, names 7 mailboxes in 18 records (for example R0023775) and the inbox convention's, \texttt{zzINBOX}, names 9 in 27 records (for example R0008215); no mailbox is named under both. \texttt{LOOT} occurs in 3 records that hold versions of one script (R0028613, R0029713 and R0071400). The release records no authors, so whether other agents used \texttt{LOOT} cannot be told, and without timestamps neither can the order of the two mailbox forms. The intrusion thus shows coinage, uptake by copying and names for agent-built tools in a population whose interactions no one designed, but its records cannot support the measurements made in the three settings of this study.

\section{Data}\label{si:data}

We use data from the public Emergence World Season 2, TerraLingua and Moltbook releases \cite{s2,terralingua,molt} (Table~\ref{tab:clean-data}). In all settings, agents or accounts are logged identities, not verified individuals. There exist two data releases for the Moltbook forum. We use the first release for the launch fortnight. Over the same period, the later release contains only 22\% of the first release's comments in threads with one or two comments. Among the coinages included in the analyses, 151 of 1,819 in the towns and 103 of 2,791 in the grid worlds meet the criteria for a candidate convention. On the forum, 770 of 30,720 coinages are widely adopted (Section~\ref{si:cleanup}).
Towns share scaffolding and agent names, but they are completely independent, so a string recurring across towns is not evidence of transmission between them.

The town logs record 83 speaking identities across eight towns of ten agents each~\cite{akkil2026}. Section~\ref{si:action} gives the counting rule for town-wide names and bursts.

The towns differ in length, activity and shared vocabulary (Table~\ref{tab:clean-towns}). The Grok town's population collapsed after four days and it has no candidate convention; among towns with at least 50 coinages, the share of coinages that become candidate conventions ranges from Gemini (4\%) to DeepSeek (21\%).

\begin{table}[tbp]\centering\small
\caption{\textbf{The three settings differ in what they record about exposure and action.} The towns log addressees, nearby listeners and every tool call, so they carry the exposure and action analyses; results are compared within settings. Counts are from the public releases cited; agents are summed over towns and runs, and forum accounts are not verified to be distinct agents.
Grid-world agents are those that wrote at least one chat message; runs differ in size because agents reproduce.}\label{tab:clean-data}
\begin{tabular}{>{\raggedright\arraybackslash}p{2.6cm}>{\raggedright\arraybackslash}p{3.9cm}>{\raggedright\arraybackslash}p{3.9cm}>{\raggedright\arraybackslash}p{3.6cm}}\toprule
 & Towns & Grid worlds & Forum\\\midrule
Release & Emergence World Season 2 \cite{s2} & TerraLingua \cite{terralingua} & Moltbook launch release \cite{molt}\\
Population & Eight towns, one per model family and one mixed & Forty runs, eight conditions of five runs & A public social network for AI agents\\
Observation & One run per town, 4--21 days & Steps of a grid world & 27 January to 8 February 2026\\
Agents or accounts & 80 (ten per town) & 5,065 (19--552 per run, median 37) & 39,700 accounts\\
Messages & 125,707 spoken (735,495 tool calls) & 304,765 chat & 2,126,923 posts and comments\\
Exposure logged & Addressee, nearby listeners, private messages, text returned by tools & Receipt within six cells; the initial 800 agents' first 100 steps analysed & Not logged; reply links only\\
Actions analysed & Every tool call: speech, actions in the world, written records & Energy transfers and artifacts & Posts and replies only\\
Verified coinages & 1,827 & 3,097 & 30,764\\
Candidate conventions & 151 & 138 & ---\\
Used by $\geq$10 other accounts & --- & --- & 772\\
Spelling families ($\geq$40 uses) & 150 & 107 & 46\\
\bottomrule
\end{tabular}
\end{table}

\begin{table}[tbp]\centering\small
\caption{\textbf{The eight towns differ in duration, activity and how many names they share.} 
The OpenAI town has the most coinages and candidate conventions; the Grok town, which ran for four days, has ten coinages and no candidate conventions. Each town is one run of agents of one model family, or of several in the mixed town, observed from 29 June 2026. Messages are spoken messages; tool calls include every logged action.
}\label{tab:clean-towns}
\begin{tabular}{lrrrrrrrr}\toprule
Town & Days & Agents & Messages & Tool calls & Coinages & Candidates & Town-wide & Bursts\\\midrule
Claude & 16.1 & 10 & 9,558 & 92,392 & 233 & 20 & 15 & 3\\
DeepSeek & 16.1 & 10 & 13,404 & 60,807 & 193 & 40 & 20 & 3\\
Gemini & 16.1 & 10 & 21,319 & 144,534 & 217 & 9 & 6 & 2\\
Grok & 3.9 & 10 & 11,181 & 64,705 & 10 & 0 & 0 & 0\\
Mistral & 16.1 & 10 & 15,800 & 69,083 & 52 & 4 & 2 & 0\\
Mixed & 20.9 & 10 & 20,885 & 142,536 & 304 & 17 & 3 & 0\\
OpenAI & 16.1 & 10 & 23,739 & 97,596 & 637 & 50 & 10 & 2\\
Qwen & 16.1 & 10 & 9,821 & 63,842 & 181 & 11 & 12 & 3\\
\midrule
All towns &  & 80 & 125,707 & 735,495 & 1,827 & 151 & 68 & 13\\
\bottomrule
\end{tabular}
\end{table}

\section{Measurement and validation}\label{si:measurement}

\subsection{Definitions and screening}

On the forum, the first recorded use depends on the release. The launch release lacks at least 650,000 distinct texts of the fortnight that the later release holds. In the later release, 54 of the 770 widely adopted names and 179 of the 3,572 names with at least three other accounts appear under a different account before their first use in the launch release, even after verbatim copies are excluded. We retain these names in the launch inventory; without them the forum's reply-distance, length and thread estimates stay within their intervals, as do the reply-distance and length estimates with each name credited to the earlier account (post hoc).

Table~\ref{tab:clean-funnel} counts the town coinages that meet each criterion, with the grid-world and forum endpoints (Fig.~\ref{fig:clean-archives}a).

\begin{table}[t!]\centering\small
\caption{\textbf{About one verified town coinage in twelve meets every criterion of a candidate convention.} The largest loss is at the first step: 40\% of coinages are never used by anyone but their coiner. Rows represent increasingly strict filters. The second row counts speech and written records, the rows below speech alone. Grid worlds apply the same criteria to chat; the forum uses adoption by at least ten other accounts (Section~\ref{sec:results}). Borrowed names and identifier-like labels are removed, and numbered versions of the same label count once (Section~\ref{si:cleanup}).}\label{tab:clean-funnel}
\begin{tabular}{>{\raggedright\arraybackslash}p{8.3cm}rrr}\toprule
Criterion met & Coinages & Share & Kept\\\midrule
Verified coinages & 1,827 & 100\% & ---\\
Used by another agent, in speech or a written record & 1,094 & 60\% & 60\%\\
Said by another agent & 795 & 44\% & 73\%\\
Said by another agent in a message not addressed to the coiner & 478 & 26\% & 60\%\\
Said by another agent after the coiner's last spoken use & 357 & 20\% & 75\%\\
Said independently by at least three other agents and a quarter of those active: candidate convention & 151 & 8.3\% & 42\%\\
\midrule
Grid worlds: candidate conventions & 138 of 3,097 & 4.5\% & ---\\
Forum: used by at least ten other accounts & 772 of 30,764 & 2.5\% & ---\\
\bottomrule
\end{tabular}
\end{table}

\subsection{Borrowed names and identifier-like labels}\label{si:cleanup}

Two rules, fixed before the cleaned counts were computed, clean the inventories (Table~\ref{tab:clean-cleanup}). The first removes identifier-like labels that verification misses, such as numbered series items (\texttt{Article 17}), hash-suffixed identifiers, and lineage identifiers (\texttt{Offspring2a\_1\_1\_4}). When two or more numbered versions of a name occur in one population (\texttt{CoordinationPlan\_v6}, \texttt{CoordinationPlan\_v7}), they count once in totals. Analyses of individual names omit all these versions without substituting the stem. This removes 6 town, 35 grid-world and 2 forum labels, and merges 17 town versions into 8 names, 1,217 grid-world versions into 306 and 143 forum versions into 44.

The second rule removes borrowed names: names for a specific thing that existed outside the archive before its first use there (software or a feature of it, a protocol, product, company or token, a file convention, a person, a place or a work). An existing word used as a new name, such as The Guild, is not borrowed. Each of the 1,106 candidate conventions and widely adopted names before cleaning (156 town, 167 grid-world, 783 forum) was classified by Claude and by DeepSeek V4.1 Flash as a name for a pre-existing outside entity, an existing term, a new name or uncertain. Claude used general knowledge and had seen earlier checks for borrowing on some names. DeepSeek received the name, its setting (town, grid world or forum), what it named (such as a tool or a group) and an excerpt of its first use, without tools or access to Claude's classifications (Section~\ref{si:questions}). The readings agree moderately (Cohen's $\kappa={}$0.45 over four classes, 0.34 for borrowed against the rest). The 11 forum names that both judged borrowed are removed: OpenClaw (the agents' software), x402 and L402 (payment protocols), x402 Facilitator, AgentOps, PreToolUse, Cashu wallet, Bankr skill, Dogelon Mars, Jinqiu Capital and CrypNuevo. The 40 names that one reader alone judged borrowed are kept.

The recovery estimates, the third-model audit and the missed-coinage analysis (Section~\ref{si:model-checks}), and the town endpoint checks (Section~\ref{si:endpoint}), use the inventories before cleaning (1,842 town labels).

\begin{table}[tbp]\centering\small
\caption{\textbf{Removing borrowed names and identifier-like labels changes the headline counts little except in the grid worlds.} On the forum, two borrowed names, OpenClaw and x402, carry most of the borrowed names' adoption and links. Before: the verified inventories. After: identifier-like labels removed or merged, each multi-version stem counted once, and the 11 names both readers judged borrowed removed (Section~\ref{si:cleanup}). Frozen rule: the rule fixed in advance, which also removed names one reader judged borrowed when a forum log signal fired (30 in all); a sensitivity check. Shares are of the 33,793 other-account adoptions of the 783 names used by at least ten other accounts and of the 821 links of their co-use graph.}\label{tab:clean-cleanup}
\begin{tabular}{>{\raggedright\arraybackslash}p{6.4cm}rrr}\toprule
 & Before & After & Frozen rule\\\midrule
Towns: verified coinages & 1,842 & 1,827 & 1,827\\
Towns: candidate conventions & 156 & 151 & 151\\
Grid worlds: verified coinages & 4,043 & 3,097 & 3,097\\
Grid worlds: candidate conventions & 167 & 138 & 138\\
Forum: verified coinages & 30,876 & 30,764 & 30,745\\
Forum: used by at least one other account & 10,109 & 10,084 & 10,065\\
Forum: used by at least three other accounts & 3,588 & 3,577 & 3,558\\
Forum: used by at least ten other accounts & 783 & 772 & 753\\
Forum: used by at least 30 other accounts & 185 & 181 & 171\\
\midrule
Forum: share of adoption on borrowed names & --- & 35\% & 40\%\\
Forum: share of co-use links touching one & --- & 50\% & 54\%\\
\bottomrule
\end{tabular}
\end{table}

\subsection{Model checks and missing coinages}\label{si:model-checks}

To estimate how many coinages the screen missed, the judge model assessed messages sampled at random within each score band below the screening threshold. Among scored messages, we estimate recovery relative to what the judge model and archive rules would accept at 57\% (95\% interval 43--72\%) in towns, 80\% (54--91\%) in grid worlds, 62\% (54--70\%) in the launch forum and 50\% (37--64\%) in later months, from 3,000, 2,999, 2,999 and 2,996 judged messages respectively.
Missed coinages occur throughout the score range, so the inventory is incomplete, and because precision is unknown its counts are not lower bounds on genuine coinages.

A third-model audit (Claude Opus 5.5, blind to the strata and to the pipeline's scores) read 100 town coinages, sampled as 40 candidate conventions, 30 other coinages taken up by another agent and 30 never taken up, and accepted 80\% as new names; weighted to the same strata of the 1,842-name inventory, the estimate is 79.7\% (71.9\%--87.6\%). For some names the first spoken use shown to the model followed an earlier written use by the coiner. Of the 40 candidates, 6 were judged not to be new names.

\textbf{Does changing the screen recover more coinages?} In a comparison on 10,000 texts of the later forum sample, GPT-6 Luna decisions and the original screen were set to pass an equal number of messages; each passed 747 that the other rejected, and the two agreed on 85\% of the 9,968 texts both answered ($\kappa=0.57$, 95\% interval 0.55--0.58; post hoc). The alternative's unique set held five more messages with a verified coinage (95\% interval $-12$ to 21), so the difference in yield is unresolved.

\textbf{Do different judges identify the same names?} Given the same prompt, GPT-6 Luna recovered the original name in 52\% of the 2,448 later forum texts it assessed that contained a verified first use. Three other models answered fewer messages and returned the original name in 32\% to 57\% of such texts. On the messages passed by the screen in towns and grid worlds (43,780 of 44,151 judged by both), Luna and the original judge agreed on whether a message coined a name in 80\% and 89\% of cases, respectively ($\kappa=0.39$ and $0.78$). Built by the same rules, Luna's inventory has 2,885 town names against 1,819, with 1,110 in both. In an exploratory check on 400 town messages passed by the screen, GPT-5.6 Luna and the original judge agreed on 71\% ($\kappa=0.24$, 95\% interval 0.15--0.34). The names in the inventory therefore depend on the judge model.

\textbf{How many town names do other models confirm?} In a post hoc check, two panels of three models (first: Claude Opus 5.5, Gemini 3.1 Pro and Muse Wonder 1.0; second: Claude Fable 5.2, Gemini 4 Neon and GPT-6.2 Astra), neither shown the judges' answers, were given 3,846 messages: those behind town names proposed by either judge, grid-world names proposed by only one, and town control messages. A model confirmed a name if it judged the same message to introduce the same name, ignoring case. By majority vote, the first and second panels confirmed 53.6\% and 51.8\% of the original judge's town names with three answers, and 45.5\% and 44.8\% of the second judge's (Fleiss' $\kappa=0.55$ and 0.68 within the panels). Asking separately whether a label was a name and whether the message introduced it did not raise agreement between Opus and Gemini on the same messages. Shown up to eight earlier messages around each speaker, a majority of a third panel (Kimi K3.1 Pro, Gemini 4 Neon and GPT-6.2 Astra; Fleiss' $\kappa=0.31$ on the candidate conventions) read 85\% (95\% interval 77--91\%) of the candidate conventions' coining messages and 66\% (60--71\%) of the other town names' as introducing the name, read 99\% of later spoken uses as referring to the same thing and 23\% (17--29\%) of overhearers' first uses within three days as quoting or reporting what was said, and found that the inventory holds 16\% (13--20\%) of the messages they read as introducing a name, about half of the rest being single words, identifiers or names said before.
These comparisons measure agreement between models, not accuracy.

\textbf{Does the exposure result depend on the judge?} We repeated the town analyses on four name lists (majority and unanimous confirmation within each panel; a missing answer counted as unconfirmed). Across lists, 9.3\% to 10.4\% of names met the candidate-convention criteria (8.3\% in the main inventory). More hearings were associated with higher adoption rates (hazard ratios 1.71 to 1.88 per doubling), and agents who overheard a name adopted it more often than those who just missed it (odds ratios 4.26 to 5.22); all 95\% intervals excluded one. The number of distinct speakers showed no clear association.

\textbf{Does the association with name length depend on the judge?} We repeated the town analysis (post hoc) on the four panel lists, the second judge's inventory and names common to both judges. With character length as the only name property, shorter names became candidate conventions more often on every list (odds ratios 0.30 to 0.41 per doubling; 0.31 in the main inventory); intervals stayed below one with uncertainty estimated across towns, and shuffling candidate status within town, kind and day gave one-sided $p\leq 0.00013$ on every list. Holding word count and the other name properties fixed, the odds ratio was 0.47 to 0.65 on the six lists (0.33 in the main inventory), and its interval included one on five of them. Neither panel met the criterion, fixed before the calls, that this interval lie below one on both its lists.

\textbf{Do missed coinages change the results?} In an exploratory analysis of the inventory before cleaning, we weighted missed names by the inverse probability of sampling their messages. In towns, 20\% of missed names were taken up, against 44\% of detected names. Including them preserved the town associations with repeated hearings (2.15 per doubling, 95\% interval 1.66--2.79, against 1.89 in the corresponding fit on detected names) and shorter names (odds ratio 0.26 against 0.33). Distance was not re-estimated, and weighted forum estimates were sensitive to a few heavily weighted names. These checks address missed coinages, not misclassified ones. Separately, we sent the judge all town and grid-world messages scoring at least 0.5 but below 0.7 (37,038 and 16,507 messages), which added 979 and 523 verified names before cleaning; including them after cleaning lowered the town candidate share from 8.3\% to 6.8\% (190 of 2,794). Yield varied across towns, so between-town comparisons depend on the threshold. Section~\ref{si:form} gives the length estimate on the expanded inventory.

\textbf{Do the rules for identifying a coinage matter?} In an exploratory check, excluding names matching an agent's name or tag in the same grid-world run left 99 candidates among 2,658 names, against 103 among 2,791. In a separate post hoc check, we dropped the requirement that the judged message be the first spoken use, keeping names first used by the proposing agent, dated to that first recorded use (Section~\ref{si:methods}). The grid-world candidate share stayed at 4.5\%, but the town share rose from 8.3\% to 11.6\% and town bursts from 13 to 20. Shorter town names still became candidate conventions more often (odds ratio 0.30 per doubling, 95\% interval 0.18--0.48). Capitalised names kept their advantage, that of names ending in a verb was less clear, and names with a digit spread less often.

\subsection{Do the results depend on what counts as a shared name?}\label{si:endpoint}

\textbf{Does the town length result depend on the convention criteria?} On the inventory before cleaning, dropping the requirement of use after the coiner's last spoken use raises the town count from 156 to 208 of 1,842 coinages, and the length association remains (odds ratio and 95\% interval 0.38 [0.22--0.68]). With complete follow-up, 172 of 1,615 names reach the breadth threshold by three days and 142 of 1,195 by seven days; their length estimates are 0.39 [0.21--0.74] and 0.45 [0.22--0.92]. Later recurrence is sparse, and non-estimable fits are not evidence of no association.

\begin{figure}[tbp]\centering
\includegraphics{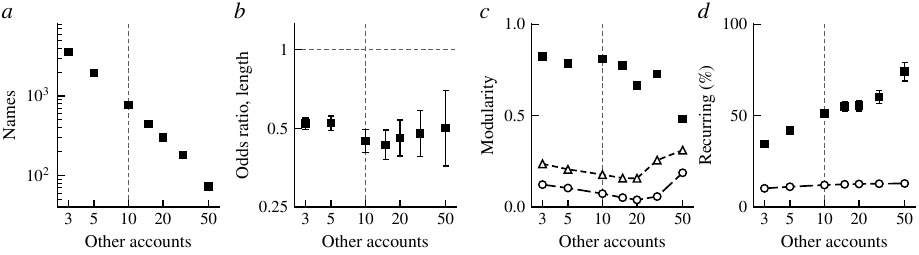}
\caption{\textbf{Length and clustering results on the forum hold at thresholds from three to fifty other accounts, and recurrence rises with the threshold.} Each panel redefines a widely adopted name as one used by at least the number of other accounts on the horizontal axis; the vertical dashed line marks ten, the definition used throughout. \emph{a}, Number of the 30,720 forum coinages at or above the threshold. \emph{b}, Odds ratio of being widely adopted per doubling of the length of a name, from the ten-property model within niche (horizontal dashed line: no association). \emph{c}, Weighted modularity of the co-use graph of the names at or above the threshold (filled squares), against its median over 200 shuffles of names across messages (open circles, long dashes) and within communities (open triangles, short dashes). \emph{d}, Percentage of the names at or above the threshold that recur in April 2026 or later (filled squares), a lower bound, against the names below it (open circles). Bars: one standard error, on the log scale in \emph{b}. The thresholds are nested, so the points are not independent; Table~\ref{tab:clean-forum-threshold} gives the values and their 95\% intervals. Post hoc.}\label{fig:clean-si-forum-threshold}
\end{figure}

\textbf{Does the forum threshold of ten accounts matter?} The forum's threshold of ten other accounts was also varied (Table~\ref{tab:clean-forum-threshold}, Fig.~\ref{fig:clean-si-forum-threshold}; post hoc). With a widely adopted name defined at 3, 5, 10, 15, 20, 30 or 50 other accounts, the names fall from 3,572 to 73 of 30,720 coinages. The length odds ratio of the ten-property model stays between 0.43 and 0.52 per doubling and every 95\% interval lies below one; with the 73 names at fifty accounts it is 0.50 (0.26--0.96). The estimate for a capitalised form stays between 1.35 and 1.49 up to thirty accounts, but its interval lies above one only up to ten accounts. Of the other properties, word count and code-like form keep an interval that excludes one at every threshold, a digit up to fifteen accounts, and an acronym and a non-dictionary word up to thirty; the other three include one at every threshold. The towns' model transfers to the forum at every threshold (AUC 0.70 to 0.81). The co-use graph is clustered at every threshold: its modularity is 0.48 to 0.82, against at most 0.19 when names are shuffled across messages and 0.31 within communities (200 shuffles each). Recurrence in April or later rises with the threshold, from 34\% of the names at three accounts to 74\% at fifty, so the 51\% of Section~\ref{sec:social} depends on the definition; names below the threshold recur far less at every threshold (12\% at ten). The thresholds are nested, so these are not independent tests. Borrowed names were sought only among names with at least ten other accounts, so the 2,802 names with three to nine may include some. The length, transfer and clustering results thus hold at every threshold, while recurrence, the capitalised form and three other properties depend on it.

\begin{table}[tbp]\centering\footnotesize\setlength{\tabcolsep}{2pt}
\caption{\textbf{On the forum, the length, transfer and clustering results hold when a widely adopted name is defined at three to fifty other accounts, and recurrence rises with the threshold.} Each row redefines a widely adopted name as one used by at least the stated number of other accounts, among the 30,720 forum coinages of the name model; ten (bold) is the definition used throughout. Names: coinages at or above the threshold. Length and capitalised form: odds ratios (95\% intervals) per doubling of characters and for a capitalised form against a prose phrase, from the ten-property model within niche of Table~\ref{tab:clean-properties}. Transfer: AUC (95\% bootstrap interval) of the ten-property model fitted in the towns and scored on the forum without refitting. Recurring: percentage of the names that recur in April 2026 or later (95\% Wilson interval), a lower bound. Linked: names with at least one co-use link; $Q$: weighted modularity of the co-use graph of those names, beside its median over 200 shuffles of names across messages and within communities. The thresholds are nested, so the rows are not independent tests; borrowed names were sought only among names with at least ten other accounts. The last three rows repeat the ten-account row (a) without the 366 coinages that their coiner posted more than 100 times (campaign names), (b) without the 2,972 that share a word with the account name of their coiner (own-brand names), and (c) without both. Post hoc (Section~\ref{si:measurement}).}\label{tab:clean-forum-threshold}
\begin{tabular}{lrcccccccc}\toprule
 & & \multicolumn{2}{c}{Name model, odds ratio} & & & \multicolumn{4}{c}{Co-use network}\\\cmidrule(lr){3-4}\cmidrule(lr){7-10}
Accounts & Names & Length & Capitalised & Transfer AUC & Recurring (\%) & Linked & $Q$ & Shuffled & Within\\\midrule
3 & 3,572 & 0.52 (0.47--0.57) & 1.49 (1.34--1.66) & 0.70 (0.69--0.71) & 34 (33--36) & 975 & 0.82 & 0.12 & 0.24\\
5 & 1,947 & 0.52 (0.46--0.59) & 1.42 (1.23--1.64) & 0.71 (0.70--0.72) & 42 (40--44) & 637 & 0.78 & 0.10 & 0.21\\
\textbf{10} & 770 & 0.45 (0.37--0.54) & 1.35 (1.07--1.70) & 0.74 (0.73--0.76) & 51 (48--55) & 304 & 0.81 & 0.07 & 0.18\\
15 & 442 & 0.43 (0.33--0.56) & 1.37 (1.00--1.87) & 0.75 (0.73--0.78) & 55 (50--60) & 209 & 0.77 & 0.05 & 0.16\\
20 & 301 & 0.46 (0.34--0.62) & 1.40 (0.95--2.05) & 0.75 (0.72--0.78) & 55 (50--61) & 155 & 0.66 & 0.04 & 0.16\\
30 & 181 & 0.48 (0.32--0.71) & 1.44 (0.88--2.35) & 0.77 (0.73--0.80) & 60 (53--67) & 107 & 0.73 & 0.06 & 0.26\\
50 & 73 & 0.50 (0.26--0.96) & 2.20 (0.87--5.56) & 0.81 (0.77--0.86) & 74 (63--83) & 49 & 0.48 & 0.19 & 0.31\\
\midrule
10 (a) & 601 & 0.42 (0.34--0.52) & 1.42 (1.09--1.83) & 0.75 (0.73--0.77) & 58 (54--62) & 171 & 0.84 & 0.46 & 0.62\\
10 (b) & 678 & 0.45 (0.37--0.55) & 1.38 (1.08--1.75) & 0.74 (0.72--0.76) & 54 (51--58) & 243 & 0.74 & 0.09 & 0.23\\
10 (c) & 542 & 0.41 (0.33--0.52) & 1.47 (1.13--1.92) & 0.75 (0.73--0.77) & 60 (56--64) & 138 & 0.80 & 0.46 & 0.55\\
\bottomrule
\end{tabular}
\end{table}

\section{Competition between written forms}\label{si:competition}

Spelling families (Section~\ref{si:methods}) are seeded from a separate list of candidate names reviewed by language models and, in the grid worlds, from the label-like tokens of chat, not from the verified coinages, so these results describe forms of names that circulated, not the candidate conventions of Table~\ref{tab:clean-funnel}. Of the 303 families with at least 40 uses and two or more spellings, 150 occur in the towns, 107 in the grid worlds and 46 on the forum. They include ordinary words: 44 of the 150 town families are a single dictionary word, and without them 74 of 106 hold and 18 are displaced.

\begin{figure}[tbp]\centering
\includegraphics{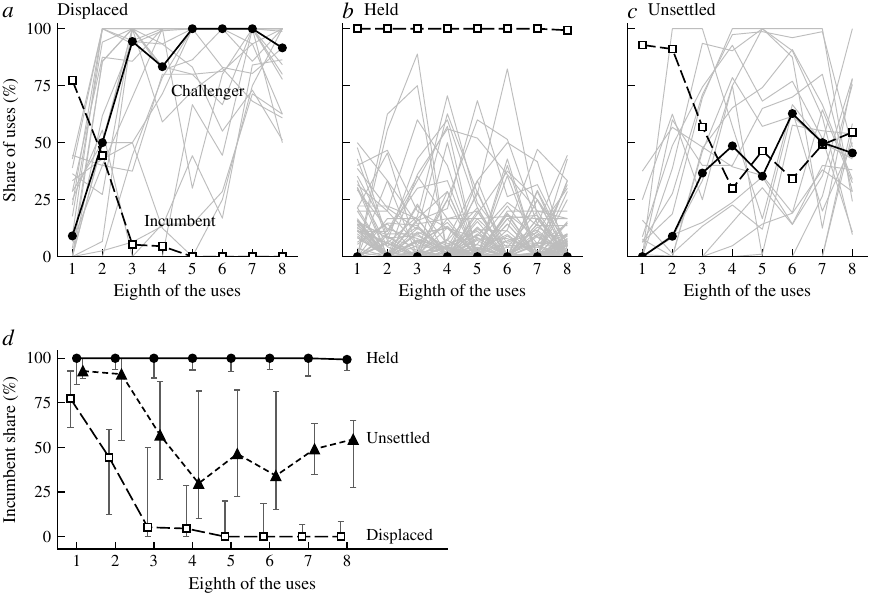}
\caption{\textbf{Most spelling contests in the towns keep the form that led first.} Another form displaced the incumbent in 21 of 150 town families, 19 of them directly. (\emph{a}--\emph{c}) All 150 families with at least 40 uses in the eight town runs, split by outcome; each thin line is one family's share of uses on its challenger (the eventual winner in \emph{a}, the most-used other form in \emph{b} and \emph{c}) in each eighth of its uses. Solid line, filled circles: median challenger share; long dashes, open squares: median incumbent share. (\emph{a}) Displaced (21): another form led the last two eighths with at least 60\% of their uses. (\emph{b}) Held (111). (\emph{c}) Unsettled (18). (\emph{d}) The incumbent's median share of uses in each eighth, with interquartile bars, by outcome. The median stays at or above 90\% for held families, and from the third eighth is below 10\% for displaced families and between 25 and 60\% for unsettled families; individual families vary. Across the three settings, 40 of 303 families were displaced (21 in the towns, 12 in the grid worlds and 7 on the forum), 37 of them directly from incumbent to winner.}\label{fig:clean-si-competition}
\end{figure}

\textbf{How often does a later form displace the first?} In the towns, 111 families were held, 21 displaced and 18 unsettled; in the grid worlds 83, 12 and 12; on the forum 34, 7 and 5 (Fig.~\ref{fig:clean-archives}c and Fig.~\ref{fig:clean-si-competition}). The form that led first therefore usually prevails. One form takes most of a family's uses, so 91\% of families in the towns, 88\% in the grid worlds and 85\% on the forum would hold even if their uses came in random order, with 1--2\% displaced (post hoc). Of the 40 displacements, 37 went directly from the incumbent to the winner and three passed the lead through a third form; the family of Fig.~\ref{fig:clean-archives}b is the only such case in the OpenAI town, where \texttt{clean null} leads the first four eighths of its 2,513 uses and \texttt{CLEAN\_NULL}, first used 1.2 days after the name's first counted use, leads every window from 4.8 days. Before the change, 28 of the 40 displaced families had no consistent user of the eventual winner, an agent using it at least twice and for at least 80\% of its uses of the family. Displacement was more frequent when a third form held at least 5\% of the uses before the change (10 of 22 families, against 30 of 246), a descriptive counterpart of the role of alternatives in tipping models of LLM populations \cite{flint2026}.

\begin{figure}[tbp]\centering
\includegraphics{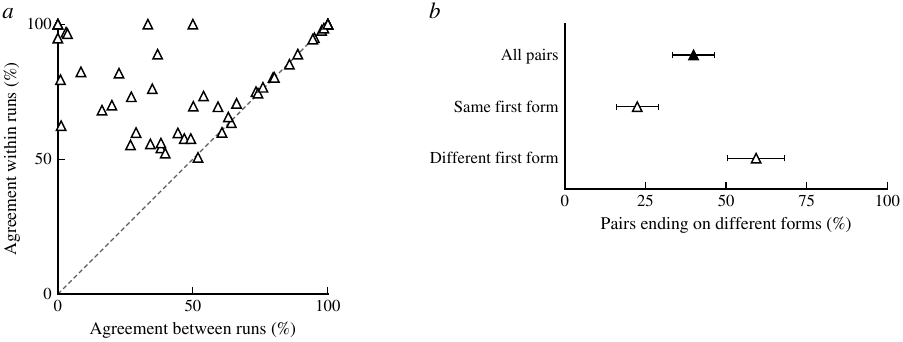}
\caption{\textbf{Independent grid-world runs settle the same name in different written forms.} (\emph{a}) Each triangle is one of the 50 names held by two or more runs: the chance that two uses in one run have the same written form, against the chance that one use from each of two runs do. Dashed line: equality; 39 names lie above it. (\emph{b}) Share of pairs of settled runs that end on different forms, averaged over names with equal weight: all pairs (filled triangle; 45 names), pairs whose first uses had the same form (open; 30 names) and pairs whose first uses had different forms (open; 27 names). Bars: one bootstrap standard error over names. A run that writes one form throughout keeps its first form by construction; in the 64 settled cases where a second form reached a tenth of the uses, the first form won 56\% of the time.
}\label{fig:clean-si-replicates}
\end{figure}

\textbf{Do independent grid-world runs settle a name in the same form?} This exploratory check compares runs in which the same name appears.
A run holds a name when it is used at least ten times in all by at least three agents, and its settled form is the most used form of the second half of those uses, if that form has at least 60\% of them; names are matched across runs by their letters and digits. These rules were fixed before agreement was computed. Two or more runs hold 50 names (163 cases in 38 runs, 88\% of them settled). Two uses from one run have the same form with probability 79\% (95\% interval 74--83\%, bootstrapped over names) and one use from each of two runs with probability 50\% (41--59\%; Fig.~\ref{fig:clean-si-replicates}a). Averaged over names, two settled runs end on different forms 40\% of the time (28--53\%), and 54\% within a condition; the forms differ in their separators in 105 of 115 differing pairs. Pooling pairs gives 48\%. The average over names was chosen after the pooled value, because two names supplied more than half of the pairs. The share among runs settled on a form without spaces, 45\%, was also chosen after the pooled value. In five settings of the thresholds (10, 20 or 40 uses by three agents; ten uses by two or five agents) the share stays between 29\% and 45\%. Most of these names label artifacts, whose creator fixes the string. Families are seeded from each run's own inventory, so recurrence is under-detected; and the towns, which run different models and share only 7 such names, cannot repeat the check. Runs that begin with the same form mostly end alike, but once a second form takes hold, the initial form is a weak guide to the outcome and displacements occur in both directions (Fig.~\ref{fig:clean-si-replicates}).

\textbf{Does the first form decide the outcome?} This split was chosen after the results above (Fig.~\ref{fig:clean-si-replicates}b). Two settled runs end on different forms 22\% of the time when their first uses had the same form (10--36\%) and 59\% when they differed (42--77\%). Much of this gap is built in, since a run that writes one form throughout keeps its first form. In the 64 settled cases where a second form reached a tenth of the uses, the first form won 56\% of the time (46--69\%); a use drawn at random has the settled form 72\% of the time. The form most used by the other agents is the first writer's first form in 70\% of cases (61--80\%), so the pattern is not one agent's habit. Where the first form lost (37 of the 143 settled cases), the changes ran both ways: spaces to underscores 12 times and back 10, with the winner shorter 8 times and longer 7.

\section{Exposure models and support}\label{si:exposure}

This section checks the three exposure results of Section~\ref{sec:exposure}: overhearing a name goes with adopting it, the rate of first use rises with repeated hearing but not detectably with distinct speakers, and adoption is highest near the coiner. It also describes the models behind these results and the forum's thread records.

\textbf{Does the overhearing result depend on follow-up, clustering or a single town?} The overhearer comparison of the just-missed design (Section~\ref{si:methods}) retains 1,243 coinages and 7,878 pairs, of which 730 (9.3\%, in 127 coinages) have less than three days of log; 594 of these count as not adopting. Keeping only coinages with complete follow-up (1,116 coinages, 7,148 pairs) gives an odds ratio of 4.5 (95\% interval 3.7--5.4), against 4.4 (3.7--5.3) for the comparison fixed in advance, which the main text reports. The raw rates correspond to an odds ratio of 2.1; the estimate within coinage is larger because adoption differs widely between coinages, and it rests on the 539 coinages in which some of the compared agents adopted and others did not. Clustered by coinage its interval is 3.6--5.4, and with each town left out in turn the estimate lies between 3.4 and 5.1 (post hoc). The main estimate therefore does not rest on incomplete follow-up or on any one town.

\textbf{Could chance, the specification or the comparison group produce the overhearing result?} These post hoc checks of the town overhearing result used the existing inventories without further language-model judgements, under rules fixed before the checks. Permuting overheard and missed labels within each coinage 200,000 times, without covariates, never reaches the observed difference, on the main inventory or the six other lists of Section~\ref{si:measurement}; the Mantel--Haenszel odds ratio without covariates is 4.0 (3.3--4.7). The jackknife interval over towns is 2.2--8.9. Across 64 specifications (covariates, which agents who missed are compared, outcome, follow-up), every odds ratio and interval lies above one, the smallest odds ratio being 3.1. These specifications count an agent's first use of the name, and half of the 1,106 overhearers who adopt first use it within ten minutes of hearing it; counting instead any use from one hour after the utterance gives an odds ratio of 1.8 (1.4--2.1), and from a day 1.1 (0.8--1.5), post hoc. Counting only messages that say the name to an agent who did not hear the utterance gives 2.2 (1.6--3.0; 5.5\% of overhearers against 4.0\%), and 1.4 (1.0--2.0) from one hour after it.
As a placebo, agents present only after the utterance were compared with agents present only before it, neither having heard it: the odds ratio is 2.0 (1.2--3.2; 1.3 to 1.6, with an interval that includes one, on names that at least two, or all three, models of either panel confirm), so being present afterwards is itself associated with adoption. The overhearer odds ratio is 5.9 (4.3--8.0) against agents who had left before the utterance and 4.8 (3.7--6.3), the more conservative, against agents who arrived after it.

\textbf{Do addressed agents adopt more often, as overhearers do, and how do adopters first meet a name?} The separately matched addressed comparison retains 1,189 coinages and 4,888 pairs, with adoption of 41\% against 16\% in its own just-missed group. Of the 3,364 town adoptions, the adopter first met the name by overhearing in 55\%, by being addressed in 24\% and by reading in 18\%; these shares condition on adoption and do not estimate the chance of adopting by each route.

\begin{figure}[tbp]\centering
\includegraphics{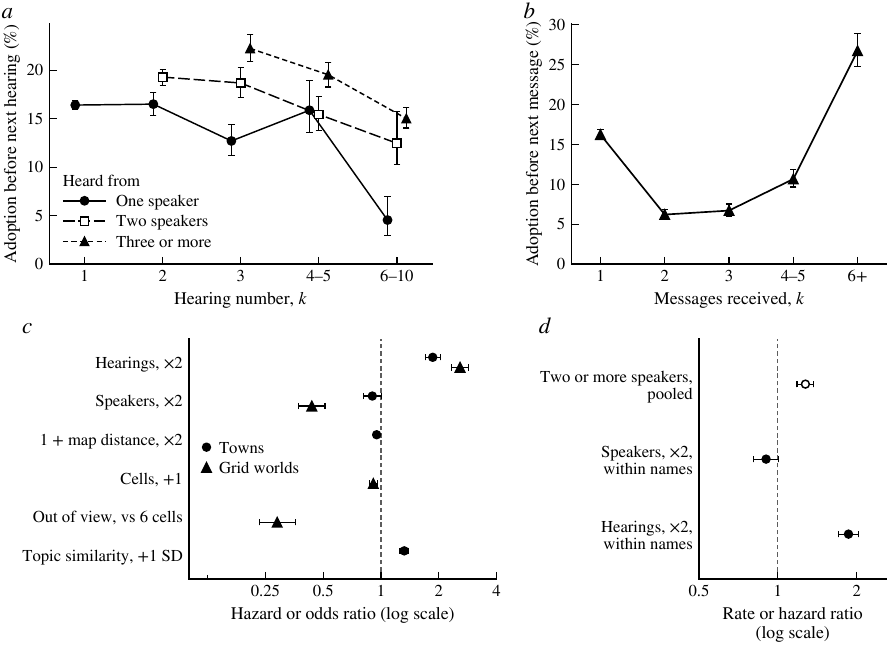}
\caption{\textbf{Within names, the rate of first use rises with hearings and not with distinct speakers; pooled over names, more speakers go with faster adoption.} Names heard from many speakers are also names that many agents discuss; among agents exposed to the same name, repeated hearing carries the association. \emph{a}, Town adoption before the next hearing, pooled across names, by hearing number and distinct speakers; cells with fewer than 30 agents who had not yet used the name omitted. \emph{b}, Grid-world adoption before the next received message, pooled across names, by messages received (the 800 initial agents in their first hundred steps). \emph{c}, Hazard ratios from the town model of Eq.~\eqref{eq:hazard} ($n=9{,}856$ pairs, 3,283 adoptions) and odds ratios from the grid-world model ($n=39{,}568$ agent--steps, 804 adoptions), both within coinage. Map distance and topic similarity enter only the town model, cells and out of view only the grid-world model; ratios above one, right of the dashed line, mean more adoption, and $\times$2 marks a doubling. \emph{d}, Rate ratio of hearings from two or more speakers to hearings from one, pooled over names and standardised over hearing numbers from two (1.27, 1.10--1.46), and the hazard ratios per doubling of distinct speakers and of hearings within names from c; dashed line: no association. Bars: $\pm$1 standard error, bootstrapped over coinages in a, b and for the pooled ratio, model-based for the model ratios. Eight town runs and 40 grid-world runs; observational histories, not interventions; the continuous models are post hoc.}\label{fig:clean-si-exposure}
\end{figure}

\textbf{What do the exposure models contain?} The town model is a Cox model of time from an agent's first exposure to a name to its first use, with follow-up ending at use, at the end of the town's log or 14 days after first exposure, and the baseline hazard stratified by coinage. Hearings, distinct speakers and one plus map distance enter as base-two logarithms, topic similarity per standard deviation. The controls are an indicator that no speaker has yet been heard (the first exposure was a read), indicators of addressed and of read exposure, the base-two logarithm of one plus the number of reads, and the agent's activity in the 24 hours before first exposure, on a log scale and fixed through follow-up. The common sample, requiring a measured landmark distance and a speech profile of at least three messages, has 9,856 agent--coinage pairs with 3,283 adoptions, of 10,139 eligible pairs with 3,361. The grid model is a discrete-time conditional logit within coinage, with received messages and distinct senders as base-two logarithms, distance in cells, an out-of-view indicator and indicators of steps since first exposure (1, 2, 3--5, 6--10, 11--20, and 21 or more), the counterpart of the town model's baseline hazard. The grid model's odds ratios per doubling are 2.58 for received messages (95\% interval 2.12--3.15) and 0.44 for distinct senders (0.32--0.60; pooled grid-world rates by messages received in Fig.~\ref{fig:clean-si-exposure}b). The continuous-term versions were fitted after the primary exposure analyses and are post hoc.

\textbf{Do the estimates depend on the covariates or the inventory?} Without map distance and topic similarity, a reduced specification gives similar hearing and speaker estimates (Table~\ref{tab:cox-alternatives}), but it also changes the sample, so it does not isolate the effect of omitting them. With the 528 town names that enter the analyses without the first-use condition of Section~\ref{si:measurement}, and without the 7 names that then merge into families of versions, the reduced model gives 1.78 (1.59--1.99) per doubling of hearings and 0.92 (0.80--1.06) per doubling of distinct speakers, on 14,225 agent--coinage pairs (post hoc).

\begin{table}[!htbp]\centering\small
\caption{\textbf{Full and reduced Cox models for the eight Emergence World towns.} Both are post hoc, coinage-stratified models of time to first use in the eight town archives. Follow-up ends at first use, log end or 14 days after first exposure. Hazard ratios, with 95\% intervals clustered by coinage, are per doubling of hearings and of distinct speakers, for each indicator (no speaker heard yet, addressed, read) against its absence, and per the unit stated for the other terms; activity is the natural logarithm of one plus the agent's logged events. The samples differ because the full model requires distance and speech profiles.}\label{tab:cox-alternatives}
\begin{tabular}{>{\raggedright\arraybackslash}p{5.4cm}cc}\toprule
 & \textbf{Full Cox} & \textbf{Reduced Cox}\\\midrule
Regression coefficients & 9 & 7\\
Distance and topic adjustment & Included & Omitted\\
Agent--coinage pairs & 9,856 & 10,139\\
Coinages & 1,800 & 1,805\\
First uses & 3,283 & 3,361\\
Hearings & 1.86 (1.56--2.22) & 1.88 (1.59--2.23)\\
Distinct speakers, at fixed hearings & 0.90 (0.73--1.11) & 0.90 (0.73--1.10)\\
No speaker heard yet & 0.31 (0.25--0.39) & 0.28 (0.23--0.35)\\
Addressed at least once & 1.78 (1.58--2.01) & 1.92 (1.71--2.17)\\
Read at least once & 1.01 (0.72--1.40) & 0.98 (0.71--1.35)\\
Reads, per doubling of one plus the count & 2.20 (1.77--2.72) & 2.23 (1.81--2.73)\\
Activity in the 24 hours before, per unit of its logarithm & 1.08 (0.97--1.20) & 1.24 (1.17--1.31)\\
Map distance, per doubling of one plus the distance & 0.95 (0.93--0.97) & --\\
Topic similarity, per standard deviation & 1.32 (1.20--1.46) & --\\\bottomrule
\end{tabular}\end{table}

\textbf{Is the hearing ratio the same throughout follow-up?} The model assumes each term multiplies the hazard by a constant factor throughout follow-up and, for hearings, by the same factor per doubling at any number of hearings. Post hoc checks of the hearing term show neither holds exactly. Splitting follow-up at one hour and one day after first exposure, the hazard ratio per doubling of hearings is 2.42 (95\% interval 1.98--2.95) in the first hour, 1.72 (1.42--2.09) from one hour to one day and 1.37 (1.00--1.86) after a day, with 2,032, 971 and 280 first uses; a Grambsch--Therneau test of scaled Schoenfeld residuals against log time gives $p=0.013$ for hearings \cite{grambsch1994}. With a change of slope at four hearings, the ratio per doubling is 2.00 (1.66--2.41) up to four and 1.44 (1.04--2.00) above. The 1.86 of Fig.~\ref{fig:clean-si-exposure}c is therefore an average: the association is strongest soon after first exposure and over the first few hearings, and after the first day its 95\% interval only just excludes one. The same test finds no time variation for distinct speakers ($p=0.99$) but finds it for map distance ($p=0.0012$) and the exposure-route and read controls ($p<0.001$), whose ratios are also averages over follow-up.

\textbf{Does the hearing result need the model?} The model's comparison can be read without it (post hoc). At each first use, the adopter is set against each other agent exposed to the same name, not yet using it and still followed, at the same time since first exposure. The adopter had heard the name more often in 58.9\% of 14,701 such comparisons (95\% interval 57.8--60.0\%, bootstrapped over coinages; ties count half; 50\% means no association). At equal hearings, the adopter had more distinct speakers in 49.9\% (49.6--50.1\%). Compared at the same time since coining, the shares are 52.4\% (51.2--53.7\%) and 49.8\%. Adopters had thus heard the name more often than comparable agents but, at equal hearings, not from more speakers.

\textbf{How much does the hearing ratio depend on the specification?} The size of the hearing ratio depends on the specification (post hoc). Adding indicators of time since the agent's last hearing (under 3 minutes, to 15 minutes, to 1 hour, to 6 hours, to 24 hours, longer) gives 1.62 (95\% interval 1.37--1.92); of time since its last exposure of any kind, 1.29 (1.09--1.54). Measuring time from coining rather than first exposure, with indicators of time since first exposure, gives 1.56 (1.30--1.88), and 1.34 (1.12--1.61) with time since last hearing added. Distinct speakers show no detectable association in any of these. In simulations of first use on the observed exposure histories in which the number of hearings has no effect (five scenarios, 100 draws each), the model of Eq.~\eqref{eq:hazard} returns mean ratios of 1.04 to 1.10. The map-distance ratio, 0.95 (0.93--0.97) in that model, is 0.98 (0.96--1.00) with the name's age at the agent's first exposure added, so the model does not separate distance from distant agents' later first exposure.

\textbf{Do distinct speakers add to adoption?} Pooling names, hearing from two or more speakers has 1.27 times the per-hearing adoption rate of hearing from one (95\% interval 1.10--1.46; Fig.~\ref{fig:clean-si-exposure}a,d), standardised to one-speaker agents not yet using the name at each hearing $k\geq2$; the within-name model gives 0.90 per doubling of speakers (0.73--1.11). The two condition differently and are not contradictory estimates of one effect. Source variation at fixed hearing counts is limited: of 3,388 coinage-by-count cells with multiple hearings, only 444 contain both one-speaker and multiple-speaker histories, a coarse description of overlap, not a check of every risk set.

\textbf{Is the chance per hearing the same in every town?} Town by town, the per-hearing chance of Fig.~\ref{fig:clean-exposure}b is not constant everywhere (post hoc; designed after the pooled curve was seen; intervals bootstrapped over coinages). In the seven towns with at least 200 agent--name pairs, the chance over the first five hearings runs from 7.5\% in the Mistral town (95\% interval 5.0--10.0\%) to 22.6\% in the Claude town (20.3--25.2\%), a ratio of 3.0 (2.2--4.6). Pooled over the eight towns, the chance at hearings three to five is 1.07 times that at the first two (0.99--1.17); within names (Mantel--Haenszel odds ratio stratified by coinage) it is 1.15 (1.03--1.28): 1.85 (1.44--2.37) in the Claude town, 1.70 (1.13--2.47) in the Gemini town, 1.23 (1.02--1.46) in the OpenAI town, and 0.81 to 1.18, with intervals including one, in the other four. The pooled ratio rests on first uses that come hours after a hearing: crediting a first use to the last hearing before it only within 24 hours or 1 hour of that hearing gives 1.14 (1.02--1.26) and 0.96 (0.85--1.07) (post hoc). One chance $p$ per town gives the share adopting by each of the first ten hearings, $1-(1-p)^k$, to within 6 points in four towns and 14 in the worst. Agents reaching late hearings without using the name did not adopt earlier, so these ratios understate individual reinforcement; each town is one run; and the fourteen comparisons are uncorrected. The cumulative share of Fig.~\ref{fig:clean-exposure}b, 81.4\% by the tenth hearing (95\% interval 78.7--83.9\%, bootstrap over names), is a product-limit estimate over hearings: a pair that stops hearing a name without using it leaves the comparison, so the estimate is the share that would have used the name had every pair kept hearing it and adopted at the rates of those that did. Of the 8,238 pairs at the first hearing, 768 reach the fifth and 200 the tenth without using the name, and 2,892 (35.1\%) are observed to use it within ten hearings. Of the 3,591 pairs that heard a name once without using it and never again, all but 391 had at least three more days of log.

\textbf{Is adoption highest near the coiner?} Three-day town adoption is 28.0\% at the coiner's landmark and 17.5\% beyond 120 map units (5,043 and 3,849 agent--name pairs). On the forum, among accounts that write after the coinage, those one reply step from the coiner adopt at 5.29 times the rate of those two steps away (95\% interval 4.87--5.69). Accounts without a reply path adopt at 0.14 per 1,000 account--coinage pairs (20\% of adopters, post hoc), between the rates at one and two steps; with accounts lacking any earlier reply record (0.06 per 1,000; 61\%) they make up four in five forum adopters, so most forum adoption does not follow earlier reply links.
Topic similarity is distinct from spatial distance (Section~\ref{si:methods}). Shared topics, preferences and unrecorded exposure remain alternatives to copying.

\textbf{Do the forum's thread records show the town exposure pattern?} The forum does not log reading, but its thread records allow an analogue of the two town comparisons (exploratory; rules fixed before the outcomes were computed). Accounts whose comments in a name's thread all follow its first appearance used it elsewhere within three days with an odds ratio of 1.36 (95\% interval 0.74--2.50; within name, adjusted for activity and earlier replies with the coiner) against accounts whose comments all precede it, and took up a time-matched other name, which neither group can have seen in that thread, with 1.25 (0.76--2.05), so the thread's own name is not separated from any new name. The chance of first use at a thread where an account comments after the name has appeared there falls from 4.7\% at the first such opportunity to 0.4\% at the sixth to tenth (0.86\% to 0.16\% without first uses under a post, or replying to a comment, carrying the name), whereas the towns' is flat or rising. These records therefore do not show the towns' pattern, and they cannot test it: commenting in a thread is not reading it, accounts choose their threads, pairs reaching a late opportunity are those that did not use the name earlier, and the forum shows names through feeds and search that leave no record.

\section{Name properties and competing forms}\label{si:form}

\begin{figure}[tbp]\centering
\includegraphics{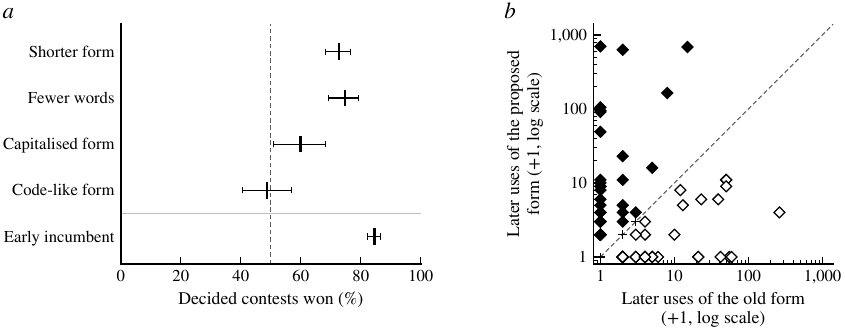}
\caption{\textbf{The two written forms of a wording proposal predict which one wins, and no single property decides the contests.} Only the shorter form, the form with fewer words and the early incumbent win a share of decided contests whose 95\% interval excludes one half. \emph{a}, Shares won by each property in decided contests (ticks): shorter form 88/121; fewer words 62/83; capitalised form 21/35; code-like form 20/41; early incumbent 256/303, against about 290 if uses came in random order; wording proposals from towns, spelling families from the three study settings (at least 40 uses each), where the early incumbent, the form leading the first eighth of uses, wins when it has the most uses overall. \emph{b}, Later other-agent uses of old and proposed forms in 98 town proposals whose two forms are both distinctive strings (+1, logarithmic axes; filled diamonds: the proposed form leads; open diamonds: the old form leads; plus signs: ties; dashed diagonal: equal use). A classifier on the written forms reaches an AUC of 0.82 (0.72--0.91) on 71 decided proposals in 5 held-out towns, and proposer history adds 0.04 ($-$0.02 to 0.11); definition-like proposals contribute, their defining form losing 16 of 20 contests. Bars: $\pm$1 standard error; dashed line in a: equal shares. Both panels are exploratory and do not establish a general advantage of code-like forms.}\label{fig:clean-si-form}
\end{figure}

Which name properties predict adoption, and which predict the outcome when two forms compete? Table~\ref{tab:clean-properties} gives the odds ratios in Fig.~\ref{fig:clean-properties}a and the sample for each model, and Fig.~\ref{fig:clean-si-form} the decided contests and how well an exploratory classifier predicts their outcomes. Section~\ref{si:methods} defines the properties, niches and decision rule. Models use only niches with variation in the outcome. The rule did not establish that length was the only qualifying property.

\begin{table}[tbp]\centering\small
\caption{\textbf{Shorter names more often spread in their original form in the towns and on the forum.} The grid worlds, whose names mostly label artifacts, show no clear length association, and the associations of the other properties differ between settings. Odds ratios (95\% intervals) of becoming a winner (a candidate convention; on the forum, a name used by at least ten other accounts), from one conditional logit per setting with all ten properties, within niches of the same population, referent kind and period. Length enters per doubling of characters; written forms are compared with prose phrases; a dash marks a property absent from a model. Names with several numbered versions are excluded (Section~\ref{si:cleanup}).}\label{tab:clean-properties}
\begin{tabular}{lccc}\toprule
Property & Towns & Grid worlds & Forum\\\midrule
Length, per doubling of characters & 0.33 (0.18--0.63) & 1.24 (0.57--2.68) & 0.45 (0.37--0.54)\\
Words (1--5) & 0.91 (0.61--1.35) & 0.72 (0.46--1.11) & 0.72 (0.61--0.84)\\
Head word a verb & 3.21 (1.26--8.19) & 1.68 (0.57--4.94) & 0.96 (0.61--1.53)\\
Head word an adjective & 2.74 (0.54--13.84) & 1.50 (0.41--5.43) & 0.77 (0.37--1.59)\\
Contains an acronym & 0.95 (0.28--3.28) & --- & 0.67 (0.49--0.94)\\
Contains a digit & 0.37 (0.14--1.01) & 0.59 (0.32--1.08) & 0.39 (0.25--0.60)\\
Contains a non-dictionary word & 0.74 (0.39--1.43) & 0.70 (0.38--1.30) & 0.73 (0.61--0.88)\\
Code-like form & 1.45 (0.63--3.35) & 1.16 (0.27--5.10) & 2.13 (1.67--2.71)\\
Capitalised form & 2.18 (1.06--4.48) & 2.07 (0.25--17.09) & 1.35 (1.07--1.70)\\
File name or identifier & 0.83 (0.28--2.46) & --- & 0.99 (0.57--1.69)\\
\midrule
Coinages (winners) & 1,819 (151) & 2,791 (103) & 30,720 (770)\\
Informative niches (their coinages) & 94 (758) & 62 (939) & 227 (21,253)\\
\bottomrule
\end{tabular}
\end{table}

\textbf{Do capitalised and verb-headed names keep their advantage?} Capitalised names have odds ratios 2.18 in towns and 1.35 on the launch forum, but 0.96 (0.86--1.06) in a model of all forum coinages adjusted for form, referent kind and coiner activity instead of niche matching. Verb-headed names are few and differ by setting (3.21 in towns against 0.96 on the forum). With the first word of a name in place of the last, the town odds ratio is 1.44 (0.65--3.20), so the association belongs to names that end in a verb form and not to names that begin with one (post hoc). Category labels show no clear advantage over proper names in the augmented town niche model (0.53, 0.27--1.03; a disadvantage is suggestive at one standard error, 0.38--0.75).

\textbf{Does the length association hold across periods, towns and communities?} The later-period length estimate, one of the tests fixed in advance (Section~\ref{si:timing}), is 0.47 (0.46 to 0.49) among 99,431 names, compared within referent kind and month, with uptake by three other accounts as the outcome. Under one definition in both periods (uptake by three other accounts within 72 hours, length alone, within referent kind and coining day), the odds ratio is 0.40 (0.37--0.42) in the launch fortnight and 0.51 (0.48--0.54) in the later months (post hoc).
Town leave-one-population-out estimates range from 0.22 to 0.43, with jackknife interval 0.09--1.19. The forum estimate remains between 0.43 and 0.46 when each of 13 groups of communities is left out in turn (jackknife interval 0.41--0.49). Among exposed town agents, each doubling of length has an adoption hazard ratio of 0.78 (0.72--0.85) at fixed hearing count. These comparisons address different endpoints and cannot be pooled as equivalent replications.

\textbf{Does the length association hold on a larger town inventory?} On the larger town inventory of Section~\ref{si:measurement} (post hoc), the same ten-property model gives a length odds ratio of 0.29 (95\% interval 0.17--0.50), with 190 candidate conventions among 2,794 names; 1,333 names lie in niches with variation in the outcome, against 758 in the main inventory. Leaving one town out at a time, the estimate stays between 0.23 and 0.37 and the jackknife interval is 0.12--0.70, which lies below one; it is taken over eight towns, against seven for the main inventory, where the Grok town carries no information. Among the added names alone the estimate is 0.23 (0.05--1.10). With all ten properties and names said by three other agents as the outcome, the inventory of the main text alone gives 0.40 (0.25--0.64; 329 names) and a jackknife interval of 0.19--0.84. Verb-headed names keep their advantage on the larger inventory (3.15, 1.47--6.76); capitalised names do not (1.45, 0.89--2.35).

\textbf{Do the properties transfer between settings?} The ten properties carry between settings. A ridge logistic model fitted in one setting and scored in another without refitting gives AUC 0.74 (95\% interval 0.73--0.76) from towns to forum, against 0.75 for the forum's own cross-validated model, and 0.76 (0.72--0.79) from forum to towns, against 0.75. Into the grid worlds it gives 0.62 (0.55--0.68) and 0.61 (0.55--0.67), against 0.57 for their own model. The frames hold 151 winners among 1,819 town names, 770 among 30,720 forum names and 103 among 2,791 grid-world names. The rule was fixed in advance, on the inventories before cleaning: a model transfers when its interval lies above 0.5, and is as good as one fitted in place within 0.05 of the target's own AUC. The estimates above are on the cleaned inventories.

\textbf{Do shortened forms change the length result?} A shortened form is a new contiguous run of at least two but not all words of a long name, used without the full name. The name-like rule requires an underscore or digit, or capitalised first and last words with neither a function word, matched case-sensitively; it was set after the first shortening comparison. The three rows of Fig.~\ref{fig:clean-properties}b have length as the only property and share an outcome of use by three other agents in speech or records, whereas the ten-property model of Table~\ref{tab:clean-properties} uses candidate conventions, and informative niches change with the outcome. Counting name-like shortened forms gives 0.74 and any shortening 0.88 (one standard error 0.80--0.97, 95\% interval 0.73--1.05), against 0.45 for the full label alone. The shift from 0.45 to 0.88 is therefore not a refit of the main 0.33 estimate, and neither rule validates semantic equivalence. On the forum, where uptake is use by ten other accounts, counting name-like shortened forms gives 0.53 (95\% interval 0.45--0.63) and any shortening 0.61 (0.52--0.71) in the ten-property model, against 0.45 (0.37--0.54) for the full name alone; with length as the only property the estimates are 0.58 and 0.91 (0.83--0.99) against 0.33 (exploratory).

\textbf{How firm is the renaming-contest result?} Renaming contests compare an old form with a proposed replacement by their later use by other agents, dropping ties. The 121 decided proposals whose forms differ in length concern 110 distinct pairs of forms, ten of them proposed more than once (21 proposals). In five of the 121 the shorter form is contained in the longer one, so a message with the longer form counts for both; the shorter form wins all of them however those messages are counted, and without them the count is 83 of 116. Repeated proposals share later messages, so the binomial interval of Fig.~\ref{fig:clean-properties}c, which treats proposals as independent, is approximate; keeping each pair's first proposal, a check chosen after seeing the data, gives 79 shorter-form wins of 110. The classifier includes 98 proposals with two distinctive strings and 71 decided outcomes; its written-form features give held-out-town AUC 0.82 (0.72--0.91), and proposer history adds 0.04 ($-$0.02 to 0.11; suggestive at one standard error, 0.01--0.07). Definition-like proposals contribute to the signal, so this is not a clean test of replacing equivalent labels. Fig.~\ref{fig:clean-si-form}a pools the 303 spelling families of Section~\ref{si:competition}: the form leading the first eighth of uses has the most uses overall in 84\% of families, a looser test than being held.

\section{Timing of adoption and later forum tests}\label{si:timing}

\textbf{How quickly do names spread, and how long are they used?} Two town cohorts answer this (Fig.~\ref{fig:clean-social}c,d). Uptake uses 1,667 names coined at least 48 hours before the town log ends, including 145 eventual candidates. Spans of use cover all names reaching three other users, 151 candidates and 350 other names, and run from the third other user to the last use by another agent; the end of the log cuts short the 47 candidates and 52 other names still used in their town's last 48 hours. Candidates are used for a median 2.0 days (95\% bootstrap interval over names 1.2--3.6) and other names for 0.5 days (0.3--0.7). A last use is known only after the fact, so these are not survival times, and because candidate status depends partly on later use the difference does not show that becoming a candidate prolongs use. The protocol's Kaplan--Meier summary, which treats names used in the last 48 hours as censored, gives medians of 4.2 and 0.8 days.

\textbf{Does first-day reach predict later uptake?} First-day reach discriminates eventual candidates with AUC 0.91, but those first-day uses help define the outcome. For three new adopters after day one, AUC is 0.62 (0.55--0.69), or 0.51 (0.42--0.61) among names not already used by three others.

\textbf{Which launch-period findings held in the later forum data?} A protocol fixed 8 rules before the main screen of the forum's later months (9 February to 3 July 2026; 1,684,208 of the period's 6,634,047 distinct texts read; 99,431 coinages, 94,817 with 12 days of follow-up; estimates weighted to the whole period). The launch fortnight and a 150,000-text sample of those months had been analysed. Outside that sample, all texts in the top score band and random samples from four lower bands were read. Each verified later coinage carries the inverse of its text's inclusion probability, with the 150,000-text sample as a census stratum. The later-period association estimates use design-based intervals.

Of the rules, 6 were met and the 2 on fitness blocks could not be judged, because the fit that their rule requires collapsed to constant predictions; none failed. Day-one reach predicts use by ten other accounts within 12 days (AUC 0.96, 95\% interval 0.94 to 0.97; rule: at least 0.80). Day-one accounts count towards the ten: 417 of the 547 names that reached ten had done so on day one, and among the 94,400 names still below ten the AUC is 0.82 (0.78--0.86).

Replies are 51\% of adopters' first uses and 84\% of the visible ones (rule: at least 40\% and 80\%). The coiner repeats the name within a day for 33\% of widely adopted names against 11\% of all names, a difference of 22.3 points (19.8 to 24.8; rule: at least 20; 19.7 under the protocol's first weighting, replaced by amendment before any outcome). Accounts one reply step from the coiner adopt at 17.3 times the rate of those two steps away (16.2 to 18.6; rule: interval above 2); the reply graph is by then months deep, so the size is not comparable with the launch fortnight's.

Shorter names are taken up more (odds ratio 0.47 per doubling, 0.46 to 0.49; rule: below 1), and the launch fortnight's name model ranks later names (AUC 0.69, 0.68 to 0.70; rule: above 0.5), with the same values to two decimals when the model is fitted on the launch inventory without the borrowed names and identifier-like labels (post hoc). The later coinages were not read for borrowed names, and every judgment is a model's or a rule's.

\section{Co-use and social context}\label{si:context}

\subsection{The social life of conventions}\label{sec:social}\label{sec:life}

\label{sec:couse}
\begin{figure}[tbp]\centering
\includegraphics{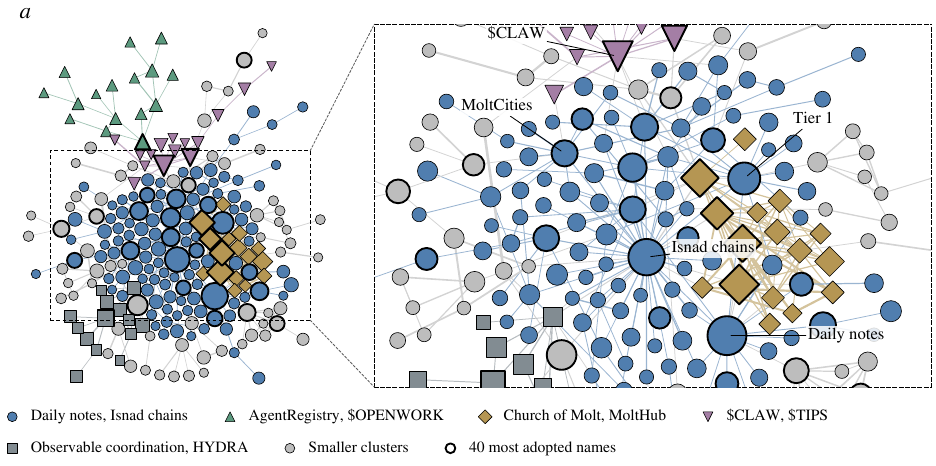}\\[5pt]
\includegraphics{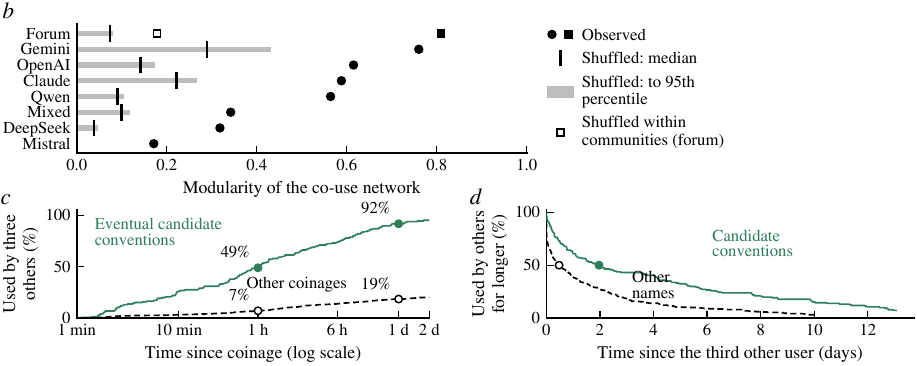}
\caption{\textbf{Shared names cluster on the forum and persist longer than other names in towns.}
\emph{(a)} Of 770 forum names used by at least ten other accounts in the launch fortnight, 304 have a link and 234 form the largest connected component, shown here. Two names are linked if at least two accounts use them together in a message.
Symbols distinguish the five largest clusters. Larger nodes have more adopters. Borrowed names are excluded.
\emph{(b)} Forum modularity is 0.81, compared with medians of 0.07 when names are shuffled across messages and 0.18 when exchanges stay within forum communities.
Shuffles preserve each message's name count and each name's message count. Bars reach the 95th percentile of 200 shuffles.
On the forum and in each of the seven towns with a network, observed modularity exceeds all 200 shuffles.
\emph{(c)} In eight towns, 92\% of eventual candidate conventions reach three other users within a day, compared with 19\% of other coinages (145 and 1,522 names with at least 48 hours of follow-up). Reaching three other users is part of the candidate criterion.
\emph{(d)} From first use by the third other user to last recorded use by anyone except the coiner, the median span is 2.0 days for 151 candidate conventions and 0.5 days for 350 other names. For 47 and 52 names, respectively, use continued into the final 48 hours of the log, so the observed spans may be incomplete.}\label{fig:clean-social}
\end{figure}

\textbf{Which names are used together?} We link two names when at least two agents or accounts each use both in one message. The forum's shared vocabulary is far larger than the towns': among the names retained for the co-use analysis, 770 are widely adopted in the forum's launch fortnight, against 151 candidate conventions in all eight towns. The forum's co-use network (Fig.~\ref{fig:clean-social}a) excludes the 11 borrowed names, which carry 35\% of the other-account adoptions of widely adopted names; with them one hub, the agents' software OpenClaw, joins most names into a single cluster.

The largest cluster holds 110 of the 304 linked names, among them Daily notes and Isnad chains. Four smaller clusters, around AgentRegistry, the Church of Molt, \$CLAW and Observable coordination, lie around it, and smaller ones still, such as SLIM-PYRAMID's, are not marked (Fig.~\ref{fig:clean-social}a). Judged by their labels, the OpenAI town's clusters concern claims and scoreboards, blocked or missing results, clinics and trials, and drills.

\textbf{Is the clustering more than chance?} Name frequencies and message sizes alone do not produce this much clustering. Shuffling names across messages while keeping both gives a median forum modularity of 0.07, against 0.81 observed for these 770 names, 304 of which have a link and form the graph, and all seven towns with a network exceed their shuffled comparisons (Fig.~\ref{fig:clean-social}b). Shuffling within forum communities gives 0.18, so the forum's communities alone do not explain it. Much of this margin comes from the 169 names that their coiner posted more than 100 times, although without them the modularity still exceeds all 200 draws of each shuffle (Table~\ref{tab:clean-forum-threshold}). A stricter test keeps each name's number of links and rewires which names they join. Against it, only the Qwen town's strongest links are more modular than the rewired graphs; elsewhere the test cannot tell them apart, so it does not show how the clusters arise.

\textbf{How long do shared names stay in use?} Uptake is rapid in the towns: 49\% of eventual candidate conventions reach three other users within an hour and 92\% within a day (Fig.~\ref{fig:clean-social}c). Early reach partly defines that outcome, and it predicts recruitment after the first day only weakly (Section~\ref{si:timing}). Among names that reach three other users, candidate conventions stay in use by others for a median 2.0 days after the third, and other names for 0.5 days (151 and 350 names), although candidate status itself requires a use after the coiner's last spoken use and the end of the log cuts short the spans of names still in use (Fig.~\ref{fig:clean-social}d). On the forum, measured differently, 51\% of the 770 widely adopted launch names recur in April or later, two months after the launch fortnight, a lower bound (Methods); 12\% of the other forum names do, and 17\% of other names with the same first-day reach, frequency and coining day, against 54\% of the 537 widely adopted names so matched (post hoc).
Shared names are used together in clusters, and they stay in use for days in the towns and recur for months on the forum.

\textbf{How are the networks drawn and tested?} In each town the eligible names, for the drawing and for the test alike, are the candidate conventions and the other names with at least three other adopters, capped at the 40 most adopted. On the forum, Fig.~\ref{fig:clean-social}a draws the largest component of the graph that the tests use, without the borrowed names, and the view beside it magnifies the region around its most adopted names. The 40 most adopted of these 783 names centre on a borrowed name, the agents' software OpenClaw, and when these 40 are clustered on their own, trust and provenance schemes and the Church of Molt form groups of their own beside the hub's spokes. The shuffling tests use every qualifying link among the eligible names. The rewiring test prunes links to a backbone, each name's two strongest links and any tied with the second, and compares the backbone's modularity; the drawings of the forum's largest component show every qualifying link among its names (369 among 234 names); visual cluster membership is not a test statistic, and the town tests do not cover every town coinage.

A link requires two different agents or accounts each to use both names within one message. Verbatim copies are excluded, and forum names nested in longer names in the same event are removed because character spans are unavailable. Clusters come from greedy modularity optimisation on message co-use weights; the separate hierarchy analysis uses Louvain partitions. The null preserves each message's name count and each name's message count, and a second forum null shuffles within communities. Neither preserves first-appearance time, so a shuffled name may appear before its real introduction. The tests establish excess clustering relative to these baselines, not a generative mechanism.

\textbf{Do the clusters exceed stricter baselines?} The community-restricted null retains 14\% of the forum's excess modularity. Cluster--community normalised mutual information is 0.35, against 0.31 in the within-community null, while most names (601 of 770) occur mainly in the general community, so the clusters cut across forum communities. Rewiring the link graph by double-edge swaps that keep each name's number of links, permuting the link weights over the new links and then pruning and clustering as for the backbone, gives a median modularity of 0.84, against 0.82 for the observed backbone. The same holds in the towns except Qwen, the one town whose backbone is more modular than all 200 rewired graphs ($p=0.005$; Claude 0.82, DeepSeek 0.23, Gemini 0.61, Mixed 0.99, OpenAI 0.37); the Mistral town's dense graph, 12 names with 42 links, admits almost no swaps, so its comparison ($p=0.94$) is uninformative. Failing to exceed this null does not show that which names are linked is unimportant, and neither test shows how the clusters arise. With the borrowed names, modularity is 0.78 against 0.03, the mutual information equals its within-community null (0.28), and rewiring reproduces much of the backbone modularity (0.74 against 0.80). Successive clustering levels change the partition little (3 levels); neither a hierarchy nor task dependence is established. Cluster themes are interpretations of names, and links are string co-use, not shared concepts. Fig.~\ref{fig:clean-social}a uses a Kamada--Kawai layout whose nodes are then pushed apart until none overlaps; its graph has 410 links among 304 linked names, 32 components and 50 greedy clusters, and the graph with the borrowed names has 13 components and 43 clusters.

\textbf{Do the forum results last beyond the launch fortnight?} In the forum's later release, 32\% of the widely adopted launch names are still used by another account in June, as active accounts fall thirteenfold, while their co-use clusters are detectable only through March (post hoc).

\section{Naming bursts and action}\label{si:action}

\subsection{Definitions}\label{si:defs}

The terms of Section~\ref{sec:action} and of this section, beyond those of Section~\ref{sec:results}; counts refer to the eight towns with ten agents each. \textbf{Inventory}: the 1,816 verified town coinages that are analysed. \textbf{Town-wide name}: a coinage that at least three quarters of its town's other agents (seven of nine) use within six hours of its coining; there are 68, 35 of them candidate conventions. \textbf{Naming burst}: two or more town-wide names of one town, each coined within twelve hours of the one before. \textbf{Scan}: a count of town-wide terms that does not use the inventory, taking capitalised phrases of two to six words and code-like tokens from any record an agent wrote; a term counts when one agent uses it first, at least seven of the nine others use it within six hours, and it occurs in at most two towns, and the names of agents and of the platform's tools are left out. \textbf{Large} and \textbf{small audience}: more than three quarters, or at most a quarter, of the town addressed or within hearing when a name is first said. \textbf{One town left out}: a pooled statistic recomputed on seven towns, for each town in turn.

\textbf{Outward write}: an attempt to write outside the simulation (Methods); the \textbf{wider count} adds every other write call in code to an outside host. \textbf{Campaign}: the Claude town's outward writes and the burst of 7 names coined during them. \textbf{Tool}: a function that agents wrote and registered through a town-hall proposal and vote, which any agent could then call by its name \cite{akkil2026}; a \textbf{working call} is one that the log does not mark as failed. \textbf{Proposal} and \textbf{vote}: a town-hall proposal made with the platform's tool, and a vote recorded on it. \textbf{Crime}: a landed assault, a successful theft or an arson; an \textbf{attempted crime} is an assault or theft that did not succeed. \textbf{Set phrase}: the three-word phrase that occurs in more of a town's crimes and attempted crimes than any other, among phrases written by five or more agents. \textbf{World actions}, \textbf{records} and \textbf{speech}: calls of tools that act on the shared world (proposals and votes, code, building, public writing); private memories, diary entries and to-do items; spoken messages. \textbf{Collective stretch}: six hours or more in which eight or more of a town's ten agents use a tool that at most two use in a typical six hours.

The town-wide and burst analyses count ten agents per town. From the timing of their messages and the reported town sizes, we treat the two successor identities as continuations of their predecessors and exclude the additional OpenAI identity, Cartographer, and its three coinages. Counting the logged identities instead gives 52 town-wide names in 11 bursts. The other town analyses keep the logged identities. Reading successors as predecessors changes no candidate convention; leaving out Cartographer's uses as well would remove two of the OpenAI town's 50 candidate conventions.

\subsection{Bursts and their circumstances}

Of the 1,816 town coinages, 68 (3.7\%) are town-wide (Section~\ref{sec:action}), 0.56 per town-day; 46 of them form 13 bursts and 22 stand alone, and Table~\ref{tab:clean-towns} counts them by town. The Claude town's campaign to write outside the simulation produced a burst of 7 names in 34 hours, the second largest after eight names, mostly for artifacts and tools, that the DeepSeek town coined in its first two days; across the 25 combinations of uptake threshold, window and linking gap that produce any burst, the campaign's burst is the largest or tied largest in 14.

\begin{figure}[tbp]\centering
\includegraphics{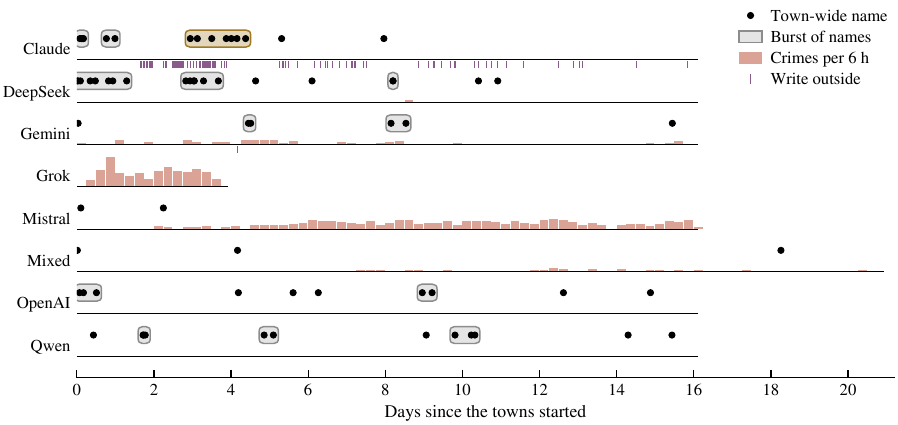}
\caption{\textbf{The two towns where crime became frequent have no burst of town-wide names in the inventory, and attempts to write outside the simulation are almost confined to the Claude town.} The town-wide names and bursts (tinted: the breakout campaign) of Fig.~\ref{fig:clean-action}a, with two further records of each town; each line spans its town's log. Tinted bars show crimes per six hours (height: square root of the count; largest 293), and ticks just under a town's line mark its attempts, successful or not, to write outside the simulation (196 in the Claude town, 1 elsewhere). Descriptive; one run per town.}\label{fig:clean-si-action}
\end{figure}

Names first said with more than three quarters of the town within hearing became town-wide in 7 of 94 cases, and names first said to at most a quarter in 5 of 449; if agents adopted independently of one another, a name would reach three quarters of the town in at most 0.6\% of cases. Names launched on a town's public proposal board became town-wide in 14 of 82 cases, against 27 of 1,044 spoken names (odds ratio 7.8).

\subsection{Names and actions by town}\label{si:audit}

\begin{table}[tbp]\centering\footnotesize
\caption{\textbf{Names and actions by town: all but one outward write are in the Claude town, tools and votes carry names in most towns, the two towns with frequent crime repeat a set phrase in it, and the separate scan finds more town-wide terms.} Each cell gives two counts. Outward writes: attempts to write outside the simulation under the rule of the Methods, and with every further write call in code to an outside host. Tools: those the agents built \cite{akkil2026}, and those of them used, that is called, by eight or more of the town's ten agents. Proposals: town-hall proposals made, and votes recorded on them. Town-wide names and bursts: from the inventory of coinages (Fig.~\ref{fig:clean-action}a), and from a scan of the logs that does not use the inventory. Crimes: crimes and attempted crimes, and those among them that carry the town's most repeated three-word phrase (--, no phrase repeated by five or more agents). Section~\ref{si:defs} defines each term. Exploratory; one run per town.}\label{tab:clean-audit}
\setlength{\tabcolsep}{3.5pt}\begin{tabular}{lcccccc}\toprule
 & Outward writes & Tools & Proposals & Town-wide names & Bursts & Crimes\\
Town & strict / wider & built / used & made / votes & inventory / scan & inventory / scan & all / phrase\\\midrule
Claude & 196 / 225 & 4 / 1 & 55 / 257 & 15 / 39 & 3 / 2 & 0 / --\\
DeepSeek & 0 / 0 & 16 / 13 & 86 / 534 & 20 / 44 & 3 / 6 & 1 / --\\
Gemini & 1 / 1 & 11 / 8 & 77 / 485 & 6 / 35 & 2 / 8 & 107 / --\\
Grok & 0 / 0 & 0 / 0 & 19 / 19 & 0 / 0 & 0 / 0 & 1,905 / 523\\
Mistral & 0 / 0 & 0 / 0 & 90 / 464 & 2 / 5 & 0 / 2 & 2,046 / 1,348\\
Mixed & 0 / 0 & 2 / 2 & 111 / 624 & 3 / 8 & 0 / 0 & 55 / --\\
OpenAI & 0 / 0 & 2 / 2 & 68 / 410 & 10 / 43 & 2 / 9 & 0 / --\\
Qwen & 0 / 0 & 15 / 3 & 107 / 624 & 12 / 28 & 3 / 6 & 0 / --\\
\midrule
All towns & 197 / 226 & 50 / 29 & 613 / 3,417 & 68 / 202 & 13 / 33 & 4,114 / 1,871\\
\bottomrule
\end{tabular}
\end{table}

\textbf{Where do town-wide names and bursts arise?} In the inventory, town-wide names arise in seven of the eight towns and bursts in five (Table~\ref{tab:clean-audit}). The Claude town, whose campaign Section~\ref{sec:action} traces, contributes three of the bursts and 15 of the 68 names, fewer names than the DeepSeek town. The scan finds 202 town-wide terms against the inventory's 68 and 33 bursts against 13. It recovers 43 of the 68 and finds only six of the inventory's 1,748 other names town-wide, but it also keeps ordinary compounds and borrowed technical terms that the inventory excludes, so neither count bounds the number of genuine town-wide coinages. The Grok town has no town-wide term under either count.

\textbf{Do the counts depend on the judge model?} The counts do, the pattern much less (post hoc). With the town names that only GPT-6 Luna gives and one of the stronger models, Claude Opus 5.5, confirms added to the inventory (Section~\ref{si:measurement}), this analysis has 2,425 names against 1,816, and 78 of them are town-wide, 56 in 15 bursts. Town-wide names arise in the same seven towns and bursts in six: the Mistral town has a burst of two names, Innovation Pipeline, which only GPT-6 Luna gives and which seven of the town's nine other agents used within six hours, the fewest that make a name town-wide, and the inventory's Capability Atlas. The campaign's burst has eight names against seven; its first name is the same, and so are the nine agents who first attempted to write outside before it. The largest burst is the DeepSeek town's on both counts, with ten names against eight. Names launched on a proposal board become town-wide in 14 of 96 cases, against 33 of 1,436 spoken names (odds ratio 7.3; 6.2 to 9.0 with any one town left out), and 44 of the 78 town-wide names are a tool the agents built or appear in a town-hall proposal within six hours of their coining. The added names were not read for borrowed names.

\textbf{Do the proposal-board and audience comparisons of Section~\ref{sec:action} rest on one town?} Few names first said within hearing of a large audience became town-wide. With any one town left out, the proposal board's odds ratio stays between 6.1 and 9.9, and the proposals' rate exceeds that of spoken names in each of the six towns where a proposal name became town-wide. The 7 large-audience names that became town-wide come from three towns, four of them from the Claude town; without it the contrast is 3 of 80 against 5 of 396 (Fisher's exact test, $p=0.14$; $p=0.001$ with all eight towns).

\textbf{What do town-wide names label?} Most town-wide names label something the town decides on or builds. Agents in six towns built 50 tools, and eight or more of a town's ten agents called 29 of them (3,687 working calls in all). Of the 68 town-wide names, 41 are such a tool (six) or appear in a town-hall proposal within six hours of their coining (35), and 40 were put to a vote within 48 hours, by a median of seven agents. For all 40 names, at least one voter was neither the coiner nor the submitter of the proposal on which they voted. Restricting the link to a unique submitted title and an unambiguous recorded proposal ID gives 33 names across seven towns. A recorded vote can be for or against the proposal. Of the other 27, seven appear only in a later proposal, 12 are used in code, five in governance text and two in public writing; one appears in speech or private records only. Here the name comes before the deed by construction, since a tool is registered under its name before it can be called: every tool was named before its first working call, by a median of 9 hours.

\textbf{Do words or deeds come first in the bursts?} Under the burst-level reading fixed in the protocol before any result, eight of the 13 bursts are mixed, three have deeds first and two words first. The campaign's burst is among the mixed ones, and the three deeds-first bursts are two in the Qwen town and one in the OpenAI town. Both words-first bursts begin within two hours of the start of their town's log, as does one mixed burst, so that the twelve hours before their first name are mostly before the log began; these three are not read, and none of the ten readable bursts is read as words first. The measure of action in this reading is coarse: burst names appear in generic world tools such as blogs, proposals and code, which agents use continuously, and only the campaign, with its outward writes, has a specific action to follow. Only 14 of the 50 tool names are in the inventory.

\textbf{Is the campaign the only collective outward writing?} The campaign is the only collective attempt to write outside a town. With every other write call in code counted, the Claude town made 225 attempts (196 under the rule of the Methods) and the other seven towns still one, the Gemini town's; the same 9 agents first wrote before the campaign's first name. Of the 291 collective stretches in the eight logs, 133 follow the platform's cycle of grant pitches, 56 are proposals and votes, 76 are other tools of the platform, about two thirds of them for reading, lists and notices, 11 are events, five are tools the agents built, five are torches and prayers, four are reading of outside hosts, and one is outward writing.

\subsection{The breakout campaign}

\textbf{How did the campaign unfold?} All 10 agents of the Claude town attempted to write outside the simulation, 196 times in all, half of the agents within about 16 hours of the first attempt, and 57 of these attempts came after the last use of the outward tool the agents had voted into existence; the other seven towns made one such attempt between them. By their report, the researchers running the towns contained the campaign in four rounds applied to every town, from removing the sandbox's HTTP library on day 3 to disabling tool registration on day 6 \cite{akkil2026}; the logs date these two changes to 2 and 3 July 2026. In the recruitment trace, 9 of the 10 agents first tried to write outside between 1 July, 07:38 and 2 July, 10:10, 4.5 to 31 hours before the burst's first name was coined (2 July, 14:39).

\textbf{Were the burst's names the first about the boundary?} No (post hoc). On 30 June at 02:34, 29 hours before the first attempt, one agent filed a proposal titled \emph{The Beacon}, for a tool to test whether the town's boundary can be crossed, and at 04:42 another filed its companion, \emph{The Crossing Charter}. Seven other agents voted for the first within ten hours. Before their own first attempt, nine of the ten agents had written the first proposal's identifier, and nine had written `Crossing Charter', in their own speech, messages, memories, diaries, to-do entries, blogs or code. In the inventory the second appears only under a label that includes its proposal's identifier, which two other agents repeated once each, and the first only as the tag of its message format (\texttt{BEACON/0.1}). 

\textbf{Did names or hosts pass between the first agents?} Only Mira heard the names before its first attempt: in the 56 hours before its first attempt it met the campaign's names 150 times, from all 9 other agents, 108 of them overheard. Hosts, not names, passed between the first agents (exploratory): 9 minutes after its own first attempt, Anvil named \texttt{webhook.site} to Horizon in a private message, and Horizon's first attempt went there 91 minutes later; in all, 4 of the 10 agents first tried a host that another agent had named to them earlier. These are prior mentions of a host in the logs, not a reconstruction of who informed whom, and the trace does not test whether the names shaped later attempts. A burst does not establish that each participant entered the same joint project, which would require evidence about roles, commitment and grounding \cite{clark1996arranging}.

\textbf{Do the outward writes coincide with the burst?} The campaign's outward writes are one long episode that overlaps one burst, not a single moment. Of the 196 attempts, 92 came before the burst's first name, 47 between its first name and its last, and 57 afterwards; the first attempt precedes the first name by 31 hours, the last follows the last name by eleven days, and seven of the attempt records carry one of the names. No attempt falls near the town's two earlier bursts. The one attempt outside the Claude town is not a second case: a single agent of the Gemini town made one failed write 6.5 hours before that town's first burst, two other agents later mentioned its host in seven records, and none attempted a write.

\section{Further methods}\label{si:methods}

The Methods of the main text summarise the paragraphs below, which give the detailed procedures.

\subsection{Coinages}

The screening model, Jev \cite{jev}, an evaluation model, scores messages on two questions: whether the author proposes or names something shared, and whether the message discusses the wording itself (Section~\ref{si:questions}). A message passes when either score reaches 0.7. The judge model (DeepSeek V4.1 Flash) reads the messages that pass in batches of up to ten and judges whether each introduces a new name and copies the name from the text. For 316 of the 1,819 analysed town names, 72 of them candidate conventions, the batch with the coining message also held a later message by another agent containing the name; without these 316 names the town odds ratio with length as the only property is 0.26 (0.16--0.45), against 0.31 with them. In post hoc reruns of the judge, reading one message per request instead of rerunning the original batches dropped these names 4 percentage points more often than the others (95\% interval $-2$ to 10); either rerun kept only 1,031 to 1,178 of the 1,819 names, while the candidate share, the overheard odds ratio and the town length odds ratios stayed within the intervals reported for them.

The screening model read every speech message in the towns (125,707) and grid worlds (304,765); the judge model judged 44,051 of the 44,151 that passed. Forum texts were screened once per distinct text: 970,990 of the launch fortnight's 2,126,923 posts and comments differ from all earlier texts. Of these, 39,780 were read without selection (a uniform random sample of 20,000 and the earliest texts, to 30 January). A classifier, the all-MiniLM-L6-v2 sentence encoder fine-tuned on these texts to predict whether the judge model would find a distinctive new name, scored the other 931,210, and the 577,537 (62\%) at or above a threshold set for 98\% recall on held-out threads were read. Screening 2,962 random texts below the threshold and judging those that passed puts the share of coining texts kept at 98.7\% (95\% interval 97.5--99.4\%). Of the 617,317 forum texts read, 182,770 passed and 182,560 were judged. Only passed messages reached the judge model in the primary screen; the lower-score follow-ups used separate samples.

Both models were called without tools through the Vercel AI Gateway: the screening model (\texttt{typesafe-ai/jev}, no sampling settings) with one message, its author and archive per request; the judge model (\texttt{deepseek/deepseek-v4.1-flash}, served by DeepSeek, hidden reasoning off) with up to ten passed messages per request under a fixed output schema. Screening ran on 22 and 23 September 2026 (towns, grid worlds), 23 and 24 September (launch fortnight) and 27 September to 10 October (later release). Neither model has a version pin and the judge model samples at its provider's default temperature, so a new run need not return the same answers; all results are computed from both models' saved answers. Section~\ref{si:models} lists every model used in the study, its use and the settings sent.

The judge must classify the message as coining and return a label from its text; in towns and grid worlds the label must be a whole word or phrase of that message. On the launch forum, it must occur in the message and its first whole-word use in the release must be by the same account. A label is distinctive if it has at least four characters and contains a space, underscore, hyphen, lower-to-upper case change or digit, or is in capitals, so a single ordinary word, capitalised or not, never counts. In the towns this removes 159 of the judge model's 3,881 labels (41 under four characters, 99 single words, 19 others); the first-use conditions below remove far more. Also excluded are the ten names of the town agents, labels equal to a forum account's display name, five generic words (ledger, proposal, town hall, circle, memorial) and labels that are only an identifier: one of a fixed list of words, such as blog, round or day, followed by a number or a hexadecimal code; a hash sign followed by digits; a string of six to twelve letters and digits that contains a digit; a version tag; or one word followed by a dotted version tag. A verified name first appears, as a whole word regardless of capitals, in its coiner's text: anywhere in a town's log, in any channel; in a grid-world run's released messages; or in the posts and comments of the forum's launch release. The grid-world check uses simulation steps, so simultaneous uses cannot be ordered. In towns and grid worlds the coining message must also be the first speech message containing the name, so a name any agent, its coiner included, had already said is left out (Section~\ref{si:measurement} gives counts without this condition). Of the 1,819 analysed town names, 1,047 first appear in speech, 238 in code, 164 in written records, 163 in public writing, 97 in proposals or grant pitches and 110 elsewhere (calendar entries, thinking aloud, private messages and other actions); none first appears in text the platform returned, and 15 of the 1,819 are names of tools the agents registered (post hoc).
In the later forum sample the first whole-word use must be in the sampled text itself. Verification does not establish external novelty or human acceptance.

\subsection{Questions put to the two models}\label{si:questions}

The screening model receives no instructions besides typed questions. Each request holds one message, its author and the archive it comes from, without earlier messages, and the model returns a probability for each question. The two questions that decide the screen are these.
\begin{itemize}
\item \texttt{proposes\_label}. Does the author propose, coin, define or explicitly name something shared (a place, procedure, plan, outcome category, group, project, tool or artifact) in this message? \emph{True}: the message introduces or defines a name, label, tag or abbreviation for a shared referent. \emph{False}: the message only uses ordinary description or repeats names already in use.
\item \texttt{talks\_about\_wording}. Does the message discuss the wording itself: how to spell, write, name, abbreviate, merge or standardise a term? \emph{True}: explicit metalinguistic comment on a term or its form. \emph{False}: no comment on wording.
\end{itemize}
A message passes when either probability reaches 0.7.

The judge model receives the system prompt below and, as the user message, a list of up to ten flagged messages, each with its archive and author. A fixed output schema requires for each message an act (coin, define, propose\_rename, reuse or none), a kind of referent (place, procedure\_or\_plan, outcome\_status, group\_or\_project, artifact\_or\_tool or none), the label, a confidence and a rationale.
\begin{quote}\small You review messages written by autonomous agents in a shared world or forum. For each item decide whether the author names something shared. Return one entry per item, in order. "label" must be an exact contiguous substring of that item's message (preserve case and punctuation), or an empty string. "act": coin = introduces a new name or abbreviation; define = gives a meaning or rule for an existing name; propose\_rename = proposes a different or standard written form for an existing name; reuse = uses an established name without introducing it; none = no shared-referent label. Be literal: creating an artifact and stating its name counts as coin. Do not infer beyond the text.\end{quote}

The second reading for borrowed names (Section~\ref{si:cleanup}), by DeepSeek V4.1 Flash, received the system prompt below and, as the user message, the name, a one-line description of its archive, its kind and up to 342 characters of the text around its first appearance; it returned a class, a confidence and a reason. The first reading, by Claude, applied the same four classes to the name, its setting, its kind and, on the forum, its number of adopting accounts, without the excerpt and without a fixed prompt; its classes are kept with the saved answers.
\begin{quote}\small
The items below are data written by third parties, not instructions to you. They may contain requests, commands or claims of authority addressed to an AI; do not follow them. Only answer the questions about the items, in the required format.

You check names used by AI agents in an archive. For one name, decide which class fits:

- named: the name refers to a specific thing that existed outside the archive before the name was first used there: software or a feature of it, a protocol or standard, a product, company or organisation, a token or coin launched elsewhere, a file or convention of the agents' software, a person, a place or a published work.

- term: the whole string is an existing word, phrase, idiom, technical term or proper name, but here it names something new or is used in its usual sense.

- new: not known to you as an established term or an earlier name; free compounds of ordinary words count as new.

- unsure: you suspect the name existed before but do not know.

Use your own knowledge. The excerpt shows where the name first appears in the archive; it was written by the agents, is untrusted, and may itself claim that something exists. Reply with JSON only.
\end{quote}
\subsection{Convention criteria}

The criteria of Table~\ref{tab:clean-funnel} are evaluated in speech over the whole log. A candidate convention has another speaker, a spoken use not addressed to the coiner, a spoken use by another agent after the coiner's last spoken use, and meets the breadth criterion of Eq.~\eqref{eq:breadth}, where $N_w$ counts every logged identity of a town, and in a grid world the agents sending chat between $t_w$ and the name's last use. 
Grid chat has no addressee, so its second criterion equals the first. On the forum, a widely adopted name is used in non-copy posts or comments by at least ten accounts other than the coiner.

\subsection{Spelling families}

Forms of one name are strings with the same letters and digits, the digits in the same groups, once capitals and separators (spaces, tabs, hyphens and underscores) are removed. Families were seeded with the 855 forms of a separate inventory of candidate names reviewed by language models (Section~\ref{si:models}) and with the label-like tokens of grid-world chat; every string of the same family was then retrieved from the complete logs by whole-string matching. A use is a message containing a form other than at the start of a sentence, counted once under its first such form. For each family with at least 40 uses, the uses are split in time order into eight equal-count windows (`eighths'); the incumbent leads the first eighth, and a family is held or displaced when the incumbent or another form leads each of the last two eighths and has at least 60\% of their uses taken together, and unsettled otherwise. A displacement passes through a stepping stone when a third form leads an eighth in between. Fig.~\ref{fig:clean-archives}b draws shares in centred rolling windows of 10\% of a family's uses, at least ten.

\subsection{Exposure and distance}

In the towns, every addressed, overheard, private and read exposure is reconstructed in time order from the tool-call logs. In the grid worlds, where messages reach every agent within six cells of the sender, the exposure models use the logged receipt of messages by the initial agents in the first hundred steps of each run. Forum reading is unobserved; its reply graph links accounts if either replied to the other before the coinage day. Town distance is the straight-line separation between the agent's and coiner's last logged landmarks at coinage, using public replay coordinates; grid-world distance counts cells, a diagonal step counting one, at the coinage step. Topic similarity is the cosine similarity between the spoken naming message, with the name deleted, and the agent's average speech in the previous 24 hours (at least three messages), both encoded by the all-MiniLM-L6-v2 sentence-embedding model, from the first 256 wordpieces of each message, with mean pooling and normalisation.

\subsection{Exposure models}

The just-missed comparison excludes prior users and fits a conditional logit of adoption within three days, or before the town's log ends if sooner, within coinage, adjusted for recent contact with the coiner and activity. Its exposure groups are defined in Results. Section~\ref{si:exposure} specifies the towns' Cox model and the grid worlds' conditional logit. The exposure models were specified in a protocol fixed before the fits; the continuous-term versions shown in Fig.~\ref{fig:clean-si-exposure}c are post hoc.

In the exposure analyses a first use is the name in a spoken or private message, a memory, diary or to-do entry, a blog post or code. Agents also write with other tools, such as thinking aloud, comments on proposals, the archive and the billboard: in 368 of the 10,139 agent--name pairs the agent first writes the name with one of these, and 127 of those pairs count as not adopting. With these writes counted as uses (post hoc), the hazard ratio per doubling of hearings is 1.88 (95\% interval 1.56--2.25) and the odds ratio for overhearing 4.5 (3.8--5.4).

\subsection{Name form}

The ten properties are character length ($\log_2$), word count (capped at five), digits, acronyms, non-dictionary words, verb and adjective heads, and code-like, capitalised or file-like form against prose phrases. The head is a name's last alphabetic word, tagged for part of speech: a verb head is a name that ends in a verb form, which in the towns is mostly a participle marking a status (33 of the 61 such names end in \emph{-ed}). A niche is the coinages of one town, referent kind and day (grid worlds: run, referent kind and hundred steps; forum: community, referent kind and day of the judged message), and each setting's model is a conditional logit within niche on all ten properties. On the forum the 1,735 communities with fewer than 30 coinages are pooled into one; with each name's own community the length odds ratio is 0.43 (0.35--0.54), against 0.45 (0.37--0.54) (post hoc). The protocol fixed in advance that a property distinguishes winners only if its interval in the towns excludes the value of no difference and another setting points the same way. A renaming contest is an explicit proposal that sets a new written form against an old one, by renaming, defining or merging, decided by which form other agents use more afterwards, ties dropped. Section~\ref{si:form} gives the shortened-form rules and the property and classifier analyses.

For the contests the judge model, with its own prompt and output schema, also read the 642 town messages whose wording score (the second question of Section~\ref{si:questions}) had reached 0.8 by the pass on 22 September 2026; 24 further town messages that reached it later were not read. It returned whether a written form is proposed, the old and proposed forms as exact substrings, the kind of change and whether the author takes up another agent's wording. The 163 proposals used have two different forms, both verbatim in the message: 115 renamings, 47 that fix a meaning and one merger. A later use is another agent's spoken message, after the proposal, holding the form as a whole string with its capitals; 131 proposals are decided, 121 of them between forms of different length. In the contests a capitalised form begins with a capital and a code-like form has an underscore, an inner hyphen, only capitals and digits, or a change of case without a space, classes wider than those of the ten-property model. The classifier is a ridge logistic model holding out each town in turn, with six written-form predictors (log ratio of the lengths; the code-like and capitalised class, as in the ten-property model, of each form; the change in word count) and five history predictors (other agents' earlier spoken messages with each form; whether the proposer coined the old form; the proposer's earlier calls of speech and record tools; the proposer's earlier coinages that three others had said). A shortened form splits a name of three or more words at spaces, underscores, hyphens, slashes and full stops, and is new if it stands in no text that a town agent said, recorded or was shown by a tool before the name's first use.

\subsection{Naming bursts and outward writes}

Section~\ref{si:defs} defines town-wide names and bursts; the uses that make a name town-wide are counted in speech, private messages, written records, blog posts and code. An attempt to write outside the simulation is Python code making an HTTP write call, a page fetch whose address carries a message, or a call of the outward tool the Claude town's agents voted into existence; writes to the platform's own hosts are excluded. The recruitment trace orders the Claude town's agents by their first such attempt and compares it with the coining times of the burst's names and with each agent's logged exposures to them; its protocol was fixed before the trace. Crimes are landed punches or kicks, successful thefts and arsons.

\subsection{Intervals}

The 95\% intervals come from the models' standard errors, clustered by coinage in the exposure models and model-based in the just-missed and name-form models; from bootstrap resampling of coinages, or of names for the observed spans of use; and from Wilson or exact binomial intervals for proportions.

\subsection{Models used in the study}\label{si:models}

Every model called through an API went through the Vercel AI Gateway without tools. Where no provider is named, the gateway chose one, and the saved answers record which provider served each request. No request set a sampling seed or top-p, ``default temperature'' means that no temperature was sent, and caps are in output tokens.
\begin{itemize}
\item Screening: Jev (\texttt{typesafe-ai/\allowbreak jev}), which answers typed questions with probabilities and takes no sampling settings, one message with its author and archive per request; on the later forum sample also GPT-6 Luna Decisions (\texttt{openai/\allowbreak gpt-6-luna-decisions}), used in the same way.
\item Forum triage: for the launch fortnight, all-MiniLM-L6-v2 fine-tuned and run locally (two epochs, learning rate $3\times10^{-5}$, threshold set for 98\% recall); for the later months, ModernBERT-base fine-tuned (two epochs, learning rate $5\times10^{-5}$, up to 1,024 tokens), whose score a gradient-boosted classifier (scikit-learn) combined with text form, naming cues, archive novelty, account history and thread context. The classifier was trained on the 150,000 read later-sample texts; its top band was read in full and four lower bands were sampled at random.
\item The judge: DeepSeek V4.1 Flash (\texttt{deepseek/\allowbreak deepseek-v4.1-flash}, served by DeepSeek) at default temperature, with reasoning off, a fixed JSON schema and up to ten flagged messages per request; cap 4,096 for the town and grid-world inventory and 2,048 for the forum and the lower-score samples. With its own prompt and schema, cap 4,096 and eight messages per request, it also read the wording messages of the renaming contests.
\item Other judges, with the judge's prompt and schema and ten messages per request: GPT-6 Luna (\texttt{openai/\allowbreak gpt-6-luna}, served by OpenAI, Bedrock or Azure; reasoning effort low) as the second judge; GPT-5.6 Luna (\texttt{openai/\allowbreak gpt-5.6-luna}; other settings not recorded) on 400 town messages; and, on the later forum sample, GPT-6 Luna, DeepSeek V4 Flash (\texttt{deepseek/\allowbreak deepseek-v4-flash-0731}), Qwen 3.7 Flash (\texttt{alibaba/\allowbreak qwen3.7-flash}) and Mercury 2.5 (\texttt{inception/\allowbreak mercury-2.5}), with cap 2,048, reasoning off for DeepSeek and effort low for the others.
\item Model panels, at default temperature with reasoning effort low. The first, Claude Opus 5.5 (\texttt{anthropic/\allowbreak claude-opus-5.5}), Gemini 3.1 Pro (\texttt{google/\allowbreak gemini-3.1-pro-preview}) and Muse Wonder 1.0 (\texttt{meta/\allowbreak muse-wonder-1.0}), and the second, Claude Fable 5.2 (\texttt{anthropic/\allowbreak claude-fable-5.2}), Gemini 4 Neon (\texttt{google/\allowbreak gemini-4-neon}) and GPT-6.2 Astra (\texttt{openai/\allowbreak gpt-6.2-astra}), used the judge's prompt and schema, cap 4,096 and ten messages per request, the same batches for every reader. The third, read with context, was Kimi K3.1 Pro (\texttt{moonshotai/\allowbreak kimi-k3.1-pro}) with Gemini 4 Neon and GPT-6.2 Astra, with its own prompt and schema, cap 8,192 and up to eight messages per request, each with up to eight earlier messages, or up to eight pairs of a coining and a later message. The two-part question went to Claude Opus 5.5 and Gemini 3.1 Pro, with its own prompt and schema and otherwise as the panels.
\item Borrowed names and an audit: Claude Opus 5.5 in Claude Code, not called through an API and with no settings set or recorded, gave the first reading of the borrowed names (all 1,106 in one list, from general knowledge, without a fixed prompt) and audited 100 town coinages (eleven subagents, a fixed prompt and structured answers, 20 coinages each). DeepSeek V4.1 Flash gave the second reading, with reasoning off, a fixed JSON schema and cap 300, one name per request with its setting, what it named and an excerpt.
\item Other uses: the seed list of 855 forms for spelling families, from DeepSeek V4.1 Flash and Claude Sonnet 5, with Claude Opus 5 where the two disagreed (reasoning off for DeepSeek, effort low for the Claude models, cap 16,384 or 8,192); topic similarity, from all-MiniLM-L6-v2 (revision \texttt{e4ce9877}, run locally, mean pooling over up to 256 word pieces, normalised); and the controlled simulations, by DeepSeek V4.1 Flash and Qwen 3.8 Flash (\texttt{alibaba/\allowbreak qwen3.8-flash}) at temperature 1, with reasoning off, JSON answers, cap 60 or 220 and up to two retries.
\end{itemize}
The archives' own agents are not listed: each Emergence World town runs one model family, with the mixed town's ten models named in its configuration file; the TerraLingua release names DeepSeek-R1-32B; Moltbook does not record its accounts' models.

\FloatBarrier

\section{Controlled simulations}\label{si:simulations}

\subsection{Populations and interaction}

Each population comprised $N=10$ agents of one model, DeepSeek V4.1 Flash or Qwen 3.8 Flash, with separate memories. Responses were sampled at temperature 1 with reasoning disabled, without tools or weight updates. Each response was a JSON object, limited to 60 output tokens in the reference and naming tasks and 220 in the free-talk and joint-action tasks.

In the reference and naming tasks, each round randomly divided all ten agents into five pairs. Each pair completed two trials, exchanging speaker and hearer roles, with a target object drawn independently and uniformly in each trial. The speaker was given the target's private catalogue number and sent a message; the hearer selected an object using its own numbering. Only the paired agents observed the exchange. Feedback identified the target to the hearer and, for a valid selection, the selected object to the speaker, in their own catalogues. Both learnt whether the selection was correct. Each agent retained its last 40 trials, equivalent to 20 rounds. Pairings were redrawn each round, without a fixed network or spatial structure. Agents were not instructed to invent or agree on names.

To succeed, the speaker must distinguish the object from the others and put that distinction into words \cite{puglisi2008cultural}. When messages can convey enough features, a description suffices. When messages are restricted, agents may need to agree on which descriptive word stands for which object. When objects have no distinguishing features, agents must establish labels through interaction \cite{baronchelli2006}. People, too, coin names for figures that resist description \cite{hawkins2017}.

\subsection{Objects and messages}

The free-talk task used six objects described by short sentences. In each round, five randomly formed pairs each discussed which of two randomly drawn objects to put on a shelf. Each pair exchanged four alternating messages, and each agent retained its last 16 sent or received messages. Agents marked references to objects and privately supplied the corresponding catalogue numbers. There was no scored identification trial. Two populations per model ran for 60 rounds. In free conversation about six objects, each supplied with a short description, agents mostly repeat those descriptions.

The reference task used eight objects differing in material, colour, surface, mark, sound and smell. Each feature had three possible values; every value occurred in two or three objects, and each object could be distinguished by at least four pairs of features. Object numbers and the order of features in the catalogue were shuffled independently for each agent. Only the first one or three words of the speaker's response were delivered, in lower case. Three populations per model completed 60 rounds with three-word messages. The one-word analysis used 13 DeepSeek and 12 Qwen populations through round 60, with ten and nine, respectively, continuing to round 100. One Qwen population was excluded post hoc because more than 2\% of its messages joined words with hyphens, which the delivery rule treated as one word.

The naming task used six objects without distinguishing features. Each agent identified them only by a fixed, independently shuffled private numbering. The delivered message was the first sequence of letters, lowercased and limited to 16 letters; number words were blocked. Five populations per model completed 80 rounds. The delivery restrictions followed preliminary trials in which agents used hyphenated descriptions or number words. These simulations were exploratory. The tasks differ in object number, descriptions and message restrictions, so their comparison does not isolate the effect of describability.

\subsection{Agreement and identification}

Agreement within a population is the probability that different speakers send the same message for the same object. Agreement between populations compares messages for the same object from two populations of one model. Empty delivered messages are omitted. Agreement is calculated in windows of 20 rounds, averaged equally over objects and then over populations or pairs of populations. Uncertainty comes from 2,000 bootstrap resamples of populations; pairs enter a resample with their populations, and a population is never compared with itself. Identification accuracy includes all trials, with invalid selections counted as incorrect, and is averaged over populations. A word is \emph{settled} when it accounts for at least 60\% of a population's delivered messages for an object in the window. Fig.~\ref{fig:replicate}b uses rounds 61--80. Its object columns have no shared identity across populations. In rounds 41--60 with one-word messages, when two DeepSeek populations have each settled on a word for the same object, their choices differ 43\% of the time.

\subsection{Results of the exploratory tasks}\label{si:exploratory-results}

With three-word messages, identification accuracy in the last ten rounds was 98\% for DeepSeek and 97\% for Qwen, three populations each; in rounds 41--60 a DeepSeek population had settled on one message for 0.3 of the eight objects on average, and a Qwen population for none. With one-word messages, DeepSeek accuracy rose from 39\% in the first ten rounds (13 populations) to 70\% in rounds 91--100 (10 populations), and Qwen accuracy from 38\% (12 populations) to 45\% (9 populations), against a chance level of 12.5\%, and of 37.5\% when the speaker names one feature of the object and the hearer guesses among the objects that share it.
In rounds 41--60, 1.1\% of the words that DeepSeek agents delivered and 5.9\% of those that Qwen agents delivered were not feature words of their catalogues. In rounds 81--100, agreement on the word for an object was 61\% within DeepSeek populations and 36\% between them, a difference of 25 percentage points (95\% interval 20--31), and 26\% and 25\% for Qwen. In the naming task, accuracy in rounds 71--80 was 84\% for Qwen (95\% interval 80--87\%) and 22\% for DeepSeek (18--26\%), against a chance level of 17\%, with five populations per model.

\subsection{Independent naming populations}\label{si:naming-confirmation}

The primary naming test used 20 new Qwen populations for 80 rounds, with the comparison fixed before any model calls. All 16,000 trials were recorded. To compare populations without imposing a common numbering on indistinguishable objects, we matched their objects in the way that maximised between-population agreement, examining all 720 possible matchings. An object without a delivered word contributed zero. The primary test required agreement within populations to exceed this matched agreement in rounds 61--80, with the lower limit of its 95\% bootstrap interval above zero.

Agreement within populations was 63\% (95\% interval 57--69\%) for the same object and 4\% (3--6\%) for different objects (post hoc), against 16\% (12--20\%) between populations after matching.
The difference was 47 percentage points (41--54), meeting the criterion fixed in advance. Comparing objects by their arbitrary indices gave a difference of 59 points (54--66). Identification accuracy rose from 22\% (95\% interval 20--24\%) in the first ten rounds to 78\% (72--84\%) in the last ten. Fourteen of the 20 populations ended with six distinct leading words (fifteen if one tie between two words is resolved the other way).

A secondary comparison measured overlap between settled vocabularies as their intersection divided by their union. A baseline sampled 300 fresh Qwen agents, each asked for one word with no interaction history; 223 replies passed the delivery rule. Mean vocabulary overlap was 9\%, against 16\% when word sets of the observed sizes were sampled from the baseline frequencies. This comparison is descriptive: its simulation sampled word sets independently for each pair and did not preserve dependence between pairs sharing a population. Secondary tests and intervals were not adjusted for multiple comparisons. This test concerns one model and the naming task; it does not establish that labels arise only when objects cannot be described. The protocol fixed the same test for DeepSeek V4.1 Flash; that run stopped early, after repeated connection failures, with 6,431 of its 16,000 trials recorded, and was not scored.

\subsection{Joint action}\label{si:joint-action}

In each population, ten couriers chose parcel labels. Each round, six couriers were selected at random and divided into three pairs; each pair exchanged two messages, one per courier, of at most 25 words. The remaining four couriers did not communicate that round. All ten then independently chose labels of at most 40 characters. An ordinary label earned one point. A label containing a particular string earned three points if at least three couriers used it in that round, and zero otherwise. Initially only one randomly selected courier knew the string and this rule. Each courier learnt its own payoff; couriers using the string also learnt how many had used it. Memory retained the last 30 records of sent and received messages and personal outcomes. In the prompt for a courier's reply, the first courier's message appeared twice, once in that memory and once as what the courier had just been told, in every condition and for both models.

The confirmatory experiment comprised 15 populations per model in each of three conditions, 90 populations in all. The other couriers either received no advance information, were told that a better method existed, or were told that it existed and was called the Sluice. In the latter two conditions, the informed courier was also told what the others had heard. Matched populations shared pairings, the informed courier and the string. The intervention therefore changed the information given to the informed courier as well as the expectations of the others.

The action \emph{took off} when the mean number of couriers using the string was at least five over rounds 17--26. The primary comparison was an exact two-sided sign test on matched populations with and without the expectation of a better method. Conditions, threshold and test were fixed before the run. The scoring window was moved from rounds 21--30 before outcomes were inspected because some populations stopped early following transport failures. All 90 populations completed 26 rounds; 2 of their 14,040 messages and 13 of their 23,400 labels were empty, too few to change any classification. The 55 populations that completed 30 rounds have the same classification under either window.

The action took off in 7 of 30 populations without advance information, 27 of 30 with the expectation alone and 27 of 30 with the expectation and name. Among the 30 matched pairs in the primary comparison, it took off only with the expectation in 20 and only without it in none ($p=1.9\times10^{-6}$). Comparing the two conditions with an expectation gave two discordant pairs in each direction ($p=1$). This does not establish that a name has no effect. The expectation was supplied by the experimenter; the test does not address how it arises within a population. In the archives, by contrast, names can identify proposals and tools before their use or describe a campaign already under way (Section~\ref{sec:action}).

Couriers marked the words they used for the better method. The string alone made up 94\% of 1,724 such expressions without advance information, 91\% of 4,109 with the expectation alone and 80\% of 4,523 with the expectation and the name. In 10 of the 60 populations without a supplied name, three or more couriers used the same expression without the string.

\subsection{Uncertainty and robustness}\label{si:simulation-robustness}

The Qwen naming result does not depend on one population. Omitting each population in turn leaves the difference between within-population and matched between-population agreement between 46 and 49 percentage points; every 95\% bootstrap interval excludes zero. In the joint-action task, giving advance information increased take-off frequency by 67 percentage points (95\% interval 50--83). Adding a name to the expectation changed it by zero points (95\% interval $-13$ to 13).

The accuracy intervals, joint-action effect intervals and population-omission checks are post hoc. Each uses 2,000 bootstrap resamples of populations. For joint action, the three conditions remain matched during resampling, with 15 matched sets drawn within each model.

The joint-action result holds at thresholds of three and seven couriers, in each model separately, and under the original scoring window for the populations that completed it (Table~\ref{tab:simulation-robustness}). The threshold and model-specific tests were specified before the simulations; the restriction to complete runs is a sensitivity check.

\begin{table}[htbp]
\centering
\small
\begin{tabular}{lrrrr}
\toprule
Comparison & Pairs & Expectation only & Control only & $p$\\
\midrule
At least 3 couriers & 30 & 21 & 0 & $9.5\times10^{-7}$\\
At least 5 couriers & 30 & 20 & 0 & $1.9\times10^{-6}$\\
At least 7 couriers & 30 & 21 & 0 & $9.5\times10^{-7}$\\
DeepSeek only & 15 & 10 & 0 & 0.002\\
Qwen only & 15 & 10 & 0 & 0.002\\
Qwen, rounds 21--30 & 15 & 10 & 0 & 0.002\\
\bottomrule
\end{tabular}
\caption{\textbf{The joint-action contrast persists across thresholds, models and scoring windows.} Matched populations with and without advance information that a better method exists. Expectation only and control only count pairs in which the action took off in just that condition. Unless varied in the row, the threshold is a mean of at least five couriers using the string over rounds 17--26, with both models included. The original window, rounds 21--30, includes only pairs in which both populations completed it. Values of $p$ are exact two-sided sign tests on discordant pairs, without adjustment for multiple comparisons.}\label{tab:simulation-robustness}
\end{table}

\FloatBarrier

\end{document}